\documentclass[11pt]{article}

\usepackage{arxiv}
\usepackage{graphicx}
\usepackage{natbib}
\usepackage{url} 
\usepackage{amssymb}
\usepackage{amsmath}
\usepackage{lmodern}
\usepackage{mathrsfs}%
\usepackage{subcaption}
\usepackage[title]{appendix}%
\usepackage{xcolor}%
\usepackage{booktabs}%
\usepackage[ruled]{algorithm2e}
\usepackage{listings}
\usepackage{amsfonts}
\usepackage{amsthm}
\usepackage{mathtools}
\mathtoolsset{showonlyrefs=true}
\usepackage{subcaption}
\usepackage{multirow}
\usepackage{bm}
\usepackage{float}
\usepackage{adjustbox}

\newtheorem{prop}{Proposition}[section]

\newcommand{\bolds}[1]{\boldsymbol{#1}}

\newcommand{\calD}{{\cal D}}
\newcommand{\calE}{{\cal E}}

\newcommand{\calG}{{\cal G}}

\newcommand{\calL}{{\cal L}}

\newcommand{\calP}{{\cal P}}
\newcommand{\calQ}{{\cal Q}}

\newcommand{\calV}{{\cal V}}
\newcommand{\calW}{{\cal W}}

\newcommand{\calZ}{{\cal Z}}

\newcommand{\bb}{\bolds{b}}
\newcommand{\bB}{\mathbf{B}}

\newcommand{\bCf}{\bolds{C}}

\newcommand{\bD}{\mathbf{D}}

\newcommand{\bP}{\mathbf{P}}

\newcommand{\bq}{\bolds{q}}
\newcommand{\bQ}{\mathbf{Q}}
\newcommand{\bQf}{\bolds{Q}}

\newcommand{\bbR}{\mathbb{R}}

\newcommand{\bS}{\mathbf{S}}

\newcommand{\bV}{\mathbf{V}}

\newcommand{\by}{\bolds{y}}
\newcommand{\bY}{\mathbf{Y}}

\newcommand{\bZ}{\mathbf{Z}}

\newcommand{\IdentityMat}{\mathbf{I}}
\newcommand{\Norm}{\mathcal{N}}
\newcommand{\bzero}{\mathbf{0}}

\newcommand{\bSigma}{\bolds{\Sigma}}

\newcommand{\bmu}{\bolds{\mu}}

\newcommand{\bLambda}{\bolds{\Lambda}}

\newcommand{\bpsi}{\bolds{\psi}}
\newcommand{\bPsi}{\bolds{\Psi}}

\newcommand{\given}{\,|\,}
\newcommand{\lrnd}{\left(}
\newcommand{\rrnd}{\right)}
\newcommand{\lsq}{\left[}
\newcommand{\rsq}{\right]}
\newcommand{\lcur}{\left\lbrace}
\newcommand{\rcur}{\right\rbrace}
\renewcommand{\tilde}{\widetilde}

\newcommand{\tCollapsedurl}{\if0\blind
	{
		\url{\tCollapsedurl}
	} \fi
	\if1\blind
	{ 
		\url{github.com/}\texttt{[url redacted in blinded version]}
	} \fi}

\title{A Cholesky construction for sparse precision matrices: the Sparse-Bartlett distribution}

\author{
Gianluca Mastrantonio\\
    \scriptsize{Dipartimento di Scienze Matematiche}\\
    \scriptsize{Politecnico di Torino}\\
    \scriptsize{\texttt{gianluca.mastrantonio@polito.it}}\\
    \And
Pierfrancesco Alaimo Di Loro\\
    \scriptsize{Dipartimento GEPLI}\\
    \scriptsize{Libera Università Maria Ss. Assunta (LUMSA)}\\
    \scriptsize{\texttt{p.alaimodiloro@lumsa.it}}\\
\And
    Marco Mingione\\
    \scriptsize{Dipartimento di Scienze Motorie, Umane e della Salute}\\
    \scriptsize{Università di Roma ``Foro Italico''}\\
    \scriptsize{\texttt{marco.mingione@uniroma4.it}}\\
}

\begin{document}
\maketitle
\begin{abstract}
We introduce a general method for constructing distributions on sparse precision matrices in Gaussian graphical models. Given a graph and a variable ordering, we determine the constrained entries of the Cholesky factor recursively from its free entries so that each missing edge corresponds to a zero in the precision matrix and adapt the Bartlett decomposition of the Wishart distribution to generate the free entries from independent auxiliary variables. The resulting ordered prior recovers the Wishart and $\calG$-Wishart distributions for complete and chordal graphs, respectively.
Averaging this ordered prior over all variable orderings yields the order-invariant \textit{Sparse-Bartlett} distribution. When the graph is unknown, we complement the proposed distribution with a spike-and-slab prior and develop a Metropolis-within-Gibbs sampler for joint inference on the graph and the precision matrix. In simulations, the proposed prior generally improves graph recovery relative to the $\calG$-Wishart. Furthermore, it exhibits more accurate predictions of held-out values in both simulations and a gene expression study.
\end{abstract}

\section{Introduction}
Accounting for dependence among the dimensions of multivariate outcomes is of pivotal importance, as its neglect can lead to suboptimal inference. One aspect of major interest about the dependence structure across outcomes is that of conditional independence, conveniently represented by means of the so-called \textit{graphical models} \citep{Lauritzen1996}. 

For Gaussian random variables, the dependence among the components of each observation is fully characterized by the covariance matrix, whose elements describe their marginal dependence, while its inverse, known as the precision matrix, encodes the conditional dependence structure through its zero pattern. When such a structure is known a priori, as is common with spatial or temporal data, the corresponding sparsity in the precision matrix can be exploited to define parsimonious models and develop efficient estimation algorithms \citep{rue2009, datta2016, Katzfuss202017}.
However, when it is unknown, the Wishart distribution represents the most natural candidate as a distribution over the space of precision matrices for Gaussian random variables, playing a significant role as a semi-conjugate prior in the context of Bayesian statistics. Nevertheless, the Wishart distribution is incapable of generating realizations presenting exact zeroes in any of its elements and therefore, when used as a prior, cannot recover the underlying sparsity structure even when the data-generating process did exhibit conditional independence. This can impact the quality of final inference and, most importantly, overshadow the underlying conditional independence patterns that have important implications in many application fields like ecology \citep{peruzzi2024spatial}, genomics \citep{opgen2006inferring}, and economics \citep{cserban2007modelling}.

Various methods for estimating sparse precision matrices have been developed under both frequentist and Bayesian paradigms. Frequentist approaches, such as node-wise regression \citep{Zhou}, graphical lasso \citep{friedman2008sparse, Avagyan}, and CLIME \citep{cai2011constrained}, are computationally efficient penalized estimation methods that, however, lack probabilistically consistent measures of uncertainty regarding the graph structure.  Embedding the same penalties in a Bayesian framework, such as the Bayesian Graphical Lasso \citep{wang2012bayesian} and the Graphical Horseshoe \citep{li2019graphical}, overcomes this issue by providing valuable probabilistic insights but sacrifices exact sparsity unless complementary strategies are adopted. Continuous shrinkage priors can provide accurate estimates of the precision matrix, and when estimation is the main goal the distinction between an exact zero and a very small entry may matter little. When the goal is the graph, exact zeros give posterior probabilities on the graph and on each edge, which measure directly the uncertainty on conditional independence, whereas continuous shrinkage priors need a thresholding rule chosen after the fit. Another Bayesian approach uses the G-Wishart distribution \citep{roverato2002hyper}, which serves as a prior on the space of sparse positive definite matrices and yields interpretable, coherent uncertainty measures.
It is characterized by a hierarchical structure, in which a distribution is assumed over a latent graph $\calG$ representing the unknown conditional dependence structure and, conditionally on this graph, the precision matrix density is taken as proportional to that of a Wishart distribution. A major practical challenge lies in evaluating the normalization constant of this conditional density, which involves integrating over all Wishart matrix elements consistent with the conditioning graph structure. Since this integral generally lacks a closed-form solution, exact evaluation must be replaced by numerical approximations.
In response,  extensive research has focused on improving the computational efficiency of the G-Wishart prior, including strategies for approximating or evaluating its normalization constant \citep{lenkoski2011computational, Wang2015, vandenBoom2021}.
Among these advancements, the implementation proposed by \cite{Willem} leverages the Gaussian distribution of the outcomes to effectively harness the full potential of the G-Wishart distribution within an efficient estimation framework.

In this paper, we propose an alternative strategy to define distributions over the space of sparse symmetric positive-definite matrices. We introduce the \textit{Ordered Sparse-Bartlett} (\textrm{OSB}) distribution, which constructs sparsity through the Cholesky factor while avoiding the numerical evaluation of graph-specific normalization constants. Rather than restricting a Wishart density directly to a prescribed sparsity pattern, we exploit deterministic relationships among the elements of the Cholesky factor to impose exact zeroes in the corresponding precision matrix. The remaining free components are assigned Bartlett-inspired distributions, so that the Wishart and $\calG$-Wishart distributions are recovered as special cases for complete and chordal graphs. Because this sequential construction depends on the ordering of the variables, we introduce variable ordering as a latent variable and define the order-invariant \textit{Sparse-Bartlett} (\textrm{SB}, or S-Bartlett) by marginalizing the \textrm{OSB} over all possible permutations of rows and columns. This strategy removes the dependence of the induced prior on an arbitrary variable ordering. 
For an unknown graph, we complement the construction with a spike-and-slab prior based on Bernoulli edge indicators \citep{mitchell1988bayesian, george1997approaches} that select the edges in the graphs. To facilitate inference, we formulate the posterior on a fixed-dimensional augmented space, thereby avoiding reversible-jump moves across sparsity patterns. The Markov chain Monte Carlo (MCMC) posterior approximation is then achieved through a tailored Metropolis-Within-Gibbs algorithm which combines random and deterministic proposals to facilitate the exploration of the target high-dimensional distribution \citep{liu2000generalised, dutta2014markov}.

The remainder of the paper is organized as follows. Section \ref{sec:graphical_model} reviews Gaussian graphical models together with the Wishart and $\calG$-Wishart distributions and the Bartlett decomposition. Section \ref{sec:hiersparse} introduces the general construction of distributions over sparse precision matrices through the Cholesky factor, defines the \textrm{OSB} distribution and derives its order-invariant version, the \textrm{SB}. Section \ref{sec:Estimation} describes the MCMC algorithm for joint posterior inference on the precision matrix and on the graph. In Section \ref{sec:sim} we compare the \textrm{SB} with the $\calG$-Wishart and CLIME in a simulation study, while in Section \ref{sec:application} we apply the proposed prior to gene expression data. Section \ref{sec:conclusion} contains some final remarks.

\section{Graphical models and precision matrices} \label{sec:graphical_model}
Let $\by_i,\, i=1,\dots,n$ be independent realizations of multivariate random variables $\bY_i\in\bbR^p$. The conditional dependence structure among the elements of $\bY_i$ is typically represented in graphical modeling through an undirected graph $\calG=\lrnd \calV, \calE\rrnd$, where $\calV=\lcur 1,\dots, p\rcur$ is the set of nodes corresponding to each element of $\bY_i$, and $\calE\subseteq\lcur (j, k)\,:\, 1\leq j < k\leq p\rcur$ is a set of edges representing links among them. Let $N(j)=\lcur k\,:\, (j,k)\in\calE \text{ or } (k,j)\in\calE\rcur\subset\calV$ define the set of neighbors induced by $\calG$ over element $j$. The links define the conditional dependence relationships between each pair of nodes, specifically $Y_{ij}=\lsq\bY_i\rsq_j$ is conditionally independent of all elements in $\calV\setminus \lrnd N(j)\cup \lcur j\rcur\rrnd$ given its neighbors $\bY_{i, N(j)}$. This property can be expressed through density functions as:
\begin{equation*}
    f_{Y_{ij}\given \bY_{i,-j}}\lrnd y_{ij}\given \by_{i,-j} \rrnd=f_{Y_{ij}\given \bY_{i,N(j)}}\lrnd y_{ij}\given \by_{i,N(j)} \rrnd,
\end{equation*}
where $\bY_{i, -j}=\lsq Y_{i1},\dots,Y_{i,j-1}, Y_{i,j+1}, \dots, Y_{ip}\rsq$.
In Gaussian Graphical Models (GGM), the random vectors are assumed to follow a multivariate Gaussian distribution $\bY_i\, \overset{ind}{\sim}\, \Norm\lrnd\bmu_i,\, \bSigma\rrnd$, where $\bmu_i$ is the $p$-dimensional mean vector of the $i$-th observation and $\bSigma$ is a common $p \times p$ symmetric positive definite covariance matrix.
Collecting the $n$ vectors in the $n \times p$ matrix $\mathbf{Y} = \lsq \bY_1, \bY_2, \dots , \bY_n \rsq^{\top}$, their joint density is:
\begin{equation}
\label{eq:jdensNorm}
    f_{\bY}(\bY\given \bmu,\, \bSigma) = \lrnd 2 \pi\rrnd^{-\frac{n\cdot p}{2}}\cdot {\left| \bSigma^{-1} \right|}^{\frac{n}{2}} \cdot \exp \lcur -\frac{1}{2}\cdot\sum_{i=1}^n (\by_i-\bmu_i)^{\top}\bSigma^{-1}(\by_i-\bmu_i)\rcur,
\end{equation}
where $\boldsymbol{\mu} = \lsq\boldsymbol{\mu}_1, \boldsymbol{\mu}_2, \dots , \boldsymbol{\mu}_n\rsq^{\top}$. Notice that the density in Equation \eqref{eq:jdensNorm} depends on $\bSigma$ only through its inverse, $\bLambda = \bSigma^{-1}$, known as the precision matrix. Hence, it can be reparametrized as $f_{\bY}(\bY\given \bmu,\, \bLambda)$. While $\bSigma$ describes the marginal variances and covariances of the elements of $\bY_i$, the elements of the precision matrix $\bLambda$ determine the conditional variances and the partial correlations. For Gaussian vectors, $\bLambda$ fully encodes the conditional dependence structure, establishing a dual relationship between the edges in $\calG$ and the non-zero elements in $\bLambda$. Consequently, recovering the unknown structure of $\calG$ to understand the conditional dependence relationships across the elements in $\bY_i$ is equivalent to identifying the sparsity pattern in $\bLambda$. However, this requires exploring the space of positive definite matrices adhering to arbitrary sparsity patterns, which poses significant challenges.

\subsection{The Wishart and $\calG$-Wishart distributions}
\label{subsec:wishart}

Before defining a distribution over the space of sparse positive definite matrices, we review the $p$-dimensional Wishart distribution. It is the most natural choice for modeling distributions over the space of arbitrary $p\times p$ positive definite matrices, say $\calP_p$, serving as a conjugate prior to the precision matrix of multivariate Gaussian random variables in Bayesian statistics.  A $p\times p$ matrix $\bLambda$ is said to follow a Wishart distribution with $\tilde{\nu}>p-1$ degrees of freedom and positive definite scale matrix $\bS$ if $\bLambda \sim \calW\lrnd\tilde{\nu}, \bS\rrnd$. We reparametrize the distribution by $\nu=\tilde{\nu}-p+1>0$ \citep{Willem}. The corresponding probability density function is given by:
\begin{equation*}
\pi^{\calW}_{\bLambda}\lrnd\bLambda\given \nu, \bS\rrnd=\frac{\left|\bLambda\right|^{(\nu-2)/2}}{\lrnd 2^{p}\cdot\left|\bS\right|\rrnd^{(\nu+p-1)/2}\cdot\Gamma_p((\nu+p-1)/2)}\cdot \exp\lcur-\frac{1}{2}\cdot \text{tr}\lrnd\bS^{-1}\bLambda\rrnd\rcur,
\end{equation*}
where $\Gamma_p(\cdot)$ denotes the multivariate Gamma function. 

The $\calG$-Wishart distribution, first introduced in \cite{roverato2002hyper}, characterizes positive definite matrices adhering to the sparse precision pattern induced by a given graph $\calG=\lrnd\calV, \calE\rrnd$. Since its inception, it has gained significant attention as a sparsity-inducing prior in GGMs, as evidenced by a substantial body of research (see e.g. \cite{mohammadi2015bayesian, Willem}, and references therein).
This distribution is defined conditionally on the zeros induced by the graph $\calG$ and has support on $\calP_{p}(\calG)\subseteq\calP_p$, i.e. the space of $p\times p$ positive-definite matrices satisfying $[\bLambda]_{jk}=0$ for all $1\leq j< k\leq p, \, (j,k)\notin\calE$. Specifically, we denote $\bLambda\given\calG \sim \calG\calW\lrnd\nu, \bS\rrnd,\, \bLambda\in\calP_p\lrnd\calG\rrnd$, a matrix $\bLambda$ that follows the $\calG$-Wishart distribution.
Its density is defined as being proportional to that of the classical Wishart, but restricted to the space of $\calP_{p}(\calG)$:
\begin{equation}
\label{eq:GWishdens}
    \pi^{\calG\calW}_{\bLambda}\lrnd\bLambda\given \calG, \nu,\bS\rrnd=\frac{\pi^{\calW}_{\bLambda}\lrnd\bLambda\given \nu, \bS\rrnd}{\int_{\calP_p\lrnd\calG\rrnd}\pi^{\calW}_{\bLambda}\lrnd\bLambda\given \nu, \bS\rrnd d\bLambda}.
\end{equation}
Although the definition of the $\calG$-Wishart density is straightforward, its practical use poses significant computational challenges. The integral that serves as a normalization constant in Equation \eqref{eq:GWishdens} lacks a closed-form solution. This is not problematic when performing inference on $\bLambda$ for a given (known) graph $\calG$ as \eqref{eq:GWishdens} can be evaluated up to a proportionality constant not depending on $\bLambda$. However, its evaluation becomes essential whenever the graph $\calG$ is unknown, and inference on the conditional dependence structure is sought. Many strategies have been proposed to approximate such a quantity, each striking different trade-offs between accuracy and computational efficiency.

\subsection{The Bartlett decomposition}
\label{subsec:bartlett}
Wishart-distributed random matrices with scale matrix $\bS$ can be expressed as transformations of Wishart-distributed random matrices with identity scale matrix $\IdentityMat_p$. Let $\bPsi$ denote the lower triangular matrix obtained via the Cholesky decomposition of $\bS = \bPsi\bPsi^{\top}$. 
Then, $\bLambda \sim \calW(\nu, \bS)$ if and only if $\bLambda=\bPsi\tilde{\bLambda}\bPsi^{\top}$, where $\tilde{\bLambda}\sim\calW\lrnd\nu, \IdentityMat_p\rrnd$.
Further, if we consider the Cholesky factorization of $\tilde{\bLambda}$ into the product of a lower-triangular matrix $\bB$ and its transpose, it follows that $\bLambda = \bPsi\bB \bB^{\top}\bPsi^{\top}$. This is known as Bartlett decomposition, and it facilitates the characterization of the distribution of $\bLambda$ in terms of independent distributions over the elements $b_{jk}$   of $\bB$, with $k=1,\dots,p , \ j= k,\ldots p$. In particular,
\begin{equation}
\label{eq:distBart} 
\tilde{\bLambda}\sim \calW\lrnd \nu, \IdentityMat_p\rrnd \, \iff \, 
\begin{aligned}
    b_{kk}^2 &\overset{ind}{\sim} \chi^2(\nu+p - k),\quad k=1,\dots,p,\\
    b_{jk} &\overset{ind}{\sim} \Norm(0,\,1),\quad j=2,\dots,p,\; k=1,\dots, j-1.
\end{aligned} 
\end{equation}
Note that the degrees of freedom of the diagonal elements can be interpreted as the sum of a base degree $\nu>0$ and the number of non-zero off-diagonal elements in column $k$.

The Bartlett decomposition can be extended to characterize the elements of $\bQ = \bPsi\bB$, which is the lower triangular matrix corresponding to the Cholesky decomposition of the original $\bLambda$, i.e. $\bLambda = \bQ \bQ^{\top}$. 
The individual elements $q_{jk}=\lsq\bQ\rsq_{jk}$ are given by:
\begin{equation}
\label{eq:q}
  q_{jk} = 
  \begin{cases}
    \psi_{kk}\cdot b_{kk} & \text{if } j = k\\
    \psi_{jk}\cdot b_{kk} + \sum_{t=k+1}^j \psi_{jt}\cdot b_{tk} & \text{if } j > k\\
    0 & \text{otherwise}.
\end{cases}
\end{equation}
Using the expression of Equation \eqref{eq:q} together with Equation \eqref{eq:distBart}, the distribution of the elements of $\bQ$ can be derived. The square of the diagonal elements are independently Gamma-distributed random variables:
\begin{equation}
    \label{eq:qdistdiag}
    q_{kk}^2 \overset{ind}{\sim} \mathrm{Ga}\lrnd\frac{\nu+ p - k}{2},\, \frac{1}{2\cdot\psi_{kk}^2} \rrnd, \quad k = 1, \dots, p.
\end{equation}
The non-zero off-diagonal elements (i.e. those below the diagonal), conditioned on the diagonal elements $q_{kk}$, are column-wise independent Gaussian random vectors:
\begin{equation}
        \label{eq:qdistoffdiag}
    \mathbf{q}_{k}\given q_{kk} \sim \Norm_{p-k} \lrnd\frac{q_{kk}}{\psi_{kk}} \cdot \boldsymbol{\psi}_{k},\, \boldsymbol{\Psi}_{kk} \boldsymbol{\Psi}^{\top}_{kk} \rrnd,
\end{equation}
where $\mathbf{q}_{k}=\mathbf{Q}_{k+1:p, k}$, $\boldsymbol{\psi}_{k}=\boldsymbol{\Psi}_{k+1:p, k}$, and $\boldsymbol{\Psi}_{kk}=\boldsymbol{\Psi}_{k+1:p, k+1:p}$.
Their distribution can be derived by considering that each column $k$ results from the sum of the constant term $\frac{q_{kk}}{\psi_{kk}}\cdot \psi_{jk}$ and the linear combination of the independent standard Gaussian random variables $b_{jk},\,j=k+1,\dots,p$ according to coefficients $\psi_{jt},\,t=k+1,\dots, p$, i.e. $\bq_k=\frac{q_{kk}}{\psi_{kk}}\cdot\bpsi_k+\bPsi_{kk}\bB_{k+1:p,k}$.
This hierarchical representation of the distribution over $\bQ$, as described in Equations \eqref{eq:qdistdiag} and \eqref{eq:qdistoffdiag}, is probabilistically equivalent to the Wishart distribution. However, while the original Wishart representation involves a complex interdependence among all matrix elements, the one relying on the Bartlett decomposition introduces a structured representation in terms of conditionally independent components. This structure can be exploited to facilitate sampling \citep{pourahmadi1999joint} or computations involving Wishart-distributed random matrices. In the particular case of the $\calG$-Wishart, it has been used to design efficient algorithms for approximating the above-mentioned normalization constant \citep{atay2005monte}.

\section{A general hierarchical prior over sparse matrices}
\label{sec:hiersparse}
The $\calG$-Wishart distribution is based on the assumption that the density of random matrices in $\calP_p(\calG)$ is proportional to that of a standard Wishart distribution. While this assumption is reasonable, it presents the inconvenience of depending on an analytically intractable normalization constant. 
Here, we propose using the Cholesky factorization beyond its traditional role.
The Cholesky decomposition allows factorizing any symmetric positive definite matrix $\bLambda$ into the product of a lower-triangular matrix $\bQ=\bCf(\bLambda)$, called the Cholesky factor, and its transpose. Conversely, every lower-triangular matrix $\bQ$ with positive diagonal can be interpreted as the Cholesky factor of a symmetric positive definite matrix $\bLambda$. 
Interestingly, 
no specific mathematical constraints are required on the elements of $\bQ$ (other than $q_{kk}:=\lsq\bQ\rsq_{kk}>0,\,k=1,\dots,p$) for the product $\bQ\bQ^{\top}$ to be symmetric and positive-definite. 
Therefore, we can leverage this decomposition to define a distribution over the space of lower-triangular matrices $\calL_p$, say $\pi_\bQ(\cdot)$. Interpreting these matrices as Cholesky factors, we can map the space of all positive-definite matrices via $\bCf^{-1}(\bQ)=\mathbf{Q} \mathbf{Q}^{\top}$.
This also holds for sparse positive-definite matrices $\bLambda=\mathbf{Q} \mathbf{Q}^{\top}\in\calP_p(\calG)$, for which $\bQ\in\calL_p\lrnd\calG\rrnd$ (i.e., the space of lower triangular matrices such that the product by their transpose has a sparsity pattern corresponding to $\calG$). Importantly, unlike the direct manipulation of the elements of $\bLambda$, sparsity constraints can be effectively imposed by operating on the elements of $\bQ$ while still ensuring that the resulting $\bLambda$ remains positive definite. This is, for instance, what is attained by the DAG-Wishart-type priors \citep{ben2011high,cao2019posterior,lee2019minimax}, which impose sparsity constraints on the elements of the Cholesky factor $\bQ$ itself. In our specification, we have the more ambitious aim of imposing zeros directly in the precision matrix by working on the elements of $\bQ$.
Crucially, we can define a density $\pi_{\bQ|\calG}\lrnd\cdot\rrnd$ with support on $\calL_p\lrnd\calG\rrnd$ such that it integrates to $1$ naturally, eliminating the need for the numerical evaluation of any normalization constant.

Let us define a $p\times p$ symmetric binary matrix $\bZ$ associated to the graph  $\calG$ such that:
\begin{equation}
    \label{eq:zmat}
    z_{jk}=\lsq\bZ\rsq_{jk}=\lsq\bZ\rsq_{kj}=\begin{cases}
        &0\quad \text{if } (k,j)\notin \calE \text{ and } j>k\\
        &1\quad \text{if } (k,j)\in \calE \text{ or } j=k,
    \end{cases},\, \quad j,k=1,\dots,p.
\end{equation}
The elements of $\bZ$ encode the sparsity pattern of the precision matrix $\bLambda$ by specifying which entries must be $0$ according to graph $\calG$, i.e.: $z_{jk} = 0  \iff \lambda_{jk}:=\lsq\bLambda\rsq_{jk}=\lsq\bLambda\rsq_{kj} = 0$.
Let us define the set of non-zero elements below the diagonal in each column as $\calZ_k=\lcur j=k+1,\dots,p\,:\,z_{jk}=1\rcur$,
with $k=1,\dots,p-1$ and size $|\calZ_k|=\sum_{j=k+1}^{p}z_{jk}=z_k$. At the same time, let $\bar{\calZ}_k$ be the set of zero elements below the diagonal of each column, with $|\bar{\calZ}_k|=\sum_{j=k+1}^p(1-z_{jk})=p-k-z_k$. From this point onward, the discussion can interchangeably refer to a given graph $\calG=\lrnd\calV, \calE\rrnd$ also using the corresponding sparsity matrix $\bZ$.

The sparsity pattern of $\bLambda$ as determined by $\bZ$ is respected if and only if the elements of $\bQ$ corresponding to $z_{jk}=0$ are in specific relationships with the others, while no constraints exist on the elements where $z_{jk}=1$. Specifically, for $1\leq k<j\leq p$:
\begin{equation}
\label{eq:sparsecondchol}
  \lambda_{jk} = 0 \iff q_{jk}=q^*_{jk}\lrnd\bQ_{1:k-1},q_{kk}\rrnd:=
  \begin{cases}
  0 & \text{if } k = 1, \\
  -\frac{1}{q_{kk}}\cdot
  \sum_{t = 1}^{k-1} q_{jt}\cdot q_{kt}  & \text{otherwise,}
  \end{cases}
\end{equation}
where $\bQ_{1:k-1}$ denotes the first $k-1$ columns of $\bQ$. This provides a straightforward mechanism to set elements of $\bLambda$ to $0$ by operating on the elements of $\bQ$. We will generally refer to the transformation in Equation \eqref{eq:sparsecondchol} applied to the free elements of the Cholesky factor as $\bQf^*_{\bZ}(\cdot):\calQ_{\bZ}\rightarrow \calL_p\lrnd\calG_{\bZ}\rrnd$, where $\calQ_{\bZ}:=\lcur (q_{kk}, q_{jk})\,:\,j\in\calZ_k,\, q_{kk}>0\rcur$ denotes the set of sparse Cholesky factors with free elements in positions given by $\bZ$.
Hence, any distribution on $\bQ$ which enforces such constraints induces a distribution on the precision matrix $\bLambda=\bQ\bQ^{\top}$ which adheres to the sparsity pattern determined by $\bZ$.
\begin{prop}[Sparse Cholesky completion]
\label{prop:sparse_cholesky_completion}
Let $\calG_{\bZ}=\lrnd\calV,\calE_{\bZ}\rrnd$ be the undirected graph on $\calV=\{1,\dots,p\}$, corresponding to the sparsity matrix $\bZ$.
For any choice of $q_{kk}>0,\, q_{jk}\in\bbR,\;k=1,\dots,p,\; j\in\calZ_k$, collected in $\bQ_{\bZ}$, the recursion in Equation \eqref{eq:sparsecondchol} uniquely determines the remaining entries of the lower-triangular matrix $\bQ$ such that:
\begin{equation*}
    \bLambda=\bCf^{-1}_\bZ(\bQ_{\bZ}):=\bQf_{\bZ}^*\lrnd\bQ_{\bZ}\rrnd\bQf_{\bZ}^*\lrnd\bQ_{\bZ}\rrnd^\top\in\calP_p\lrnd\calG_{\bZ}\rrnd.
\end{equation*}
Conversely, every $\bLambda\in\calP_p\lrnd\calG_{\bZ}\rrnd$ is obtained uniquely in this way.
In particular, any proper probability distribution on these free Cholesky coordinates induces a proper probability distribution supported on $\calP_p\lrnd\calG_{\bZ}\rrnd$.
\end{prop}
\begin{proof}
For $j>k$, the lower-triangular structure gives
\begin{equation}
\label{eq:qtolambda}
    \lambda_{jk}=\sum_{t=1}^{k-1}q_{jt}q_{kt}+q_{jk}q_{kk}.    
\end{equation}
Since $q_{kk}>0$, imposing $\lambda_{jk}=0$ and solving for $q_{jk}$ uniquely determines the latter through Equation \eqref{eq:sparsecondchol}, indeed:
\begin{equation*}
    \sum_{t=1}^{k-1}q_{jt}q_{kt}+q_{jk}q_{kk}=0\quad\iff\qquad q_{jk}=-\frac{\sum_{t=1}^{k-1}q_{jt}q_{kt}}{q_{kk}}.
\end{equation*}
Therefore, proceeding in increasing column order determines all constrained entries without imposing restrictions on the free entries.
Moreover, $\bQ$ is invertible because its diagonal entries are positive and $\bQ\bQ^\top$ is positive definite and satisfies all missing-edge constraints.
Equations \eqref{eq:qtolambda} and \eqref{eq:sparsecondchol} define a transformation:
\begin{equation*}
    \bCf^{-1}_{\bZ}(\cdot):\calQ_\bZ\rightarrow\calP_p\lrnd\calG_{\bZ}\rrnd,
\end{equation*}
such that $\bLambda=\bCf^{-1}_{\bZ}(\bQ_\bZ)$ is unique and adheres to the sparsity pattern given by $\bZ$.
Conversely, every $\bLambda\in\calP_p\lrnd\calG_{\bZ}\rrnd$ has a unique lower-triangular Cholesky factor with positive diagonal, obtained as:
\begin{equation*}
    \bCf_{\bZ}(\cdot):\calP_p\lrnd\calG_{\bZ}\rrnd\rightarrow\calQ_\bZ.
\end{equation*}
Therefore, $\bCf^{-1}_{\bZ}(\cdot)$ defines a bijection between $\calQ_\bZ$ and $\calP_p\lrnd\calG_{\bZ}\rrnd$. The final claim follows by pushing forward a proper probability distribution through this bijection.
\end{proof}

Note that Equation \eqref{eq:sparsecondchol} uniquely determines the $q_{jk}$ elements in the $k$-th column such that $z_{jk}=0$ based only on $\bQ_{1:k-1}$ and $q_{kk}$. 
We may therefore define the diagonal entries first from any joint distribution $\pi_\bQ^d(\cdot\given \bZ)$ with support on $\bbR_+^p$, while the off-diagonal elements must be defined column-wise in increasing order conditionally on the diagonal and previous columns from $(p-k)$-dimensional distributions $\pi^{o}_{\bq_k}(\cdot\given\bQ_{1:k-1},\bZ)$. In particular, for each column $k=1,\dots, p-1$, the constrained elements must be set to $q^{*}(\bQ_{1:k-1}, q_{kk})$, while the free ones can be sampled from arbitrary distributions $\pi_{\bq_{k,\calZ_k}}(\cdot)$ with support on $\bbR^{z_k}$.
This gives rise to the following sequential specification of probability kernels over the elements of $\bQ$ given $\bZ$:
 \begin{equation}
 \label{eq:sparsedens}
 \begin{aligned}
     \pi_{\bQ\given \bZ}(\bQ)&=\pi_\bQ^d\lrnd\textrm{diag}(\bQ)\rrnd\cdot \prod_{k=1}^{p-1}\pi^{o}_{\bq_k}(\bq_k\given\bQ_{1:k-1}, \bZ)=\\
     &=\pi_\bQ^d\lrnd\textrm{diag}(\bQ)\rrnd\cdot \prod_{k=1}^{p-1}\lsq\prod_{j\in\bar{\calZ}_k}\delta_{q^*_{jk}\lrnd\bQ_{1:k-1}, q_{kk}\rrnd}\lrnd q_{jk}\rrnd \cdot \pi_{\bq_{k,\calZ_k}}\lrnd\bq_{k,\calZ_k}\rrnd\rsq,     
 \end{aligned}
\end{equation}
where $\delta_a(\cdot)$ denotes the Dirac delta function in $a\in\bbR$. Each element below the diagonal of $\bQ$ is sampled either from a spike on the sparsity-inducing value determined by the previous columns and diagonal or from an arbitrary slab distribution \citep{mitchell1988bayesian}. Notably, whatever the choice of $\pi_\bQ^d(\cdot)$ and $\pi_{\bq_{k,\calZ_k}}(\cdot)$, the joint density on all free elements of $\bQ$ from Equation \eqref{eq:sparsedens} integrates to $1$ over $\calQ_\bZ$.



\subsection{The Ordered Sparse-Bartlett distribution}
\label{subsec:SBart}

Following the Bartlett decomposition in Section \ref{subsec:bartlett}, we must first define the distribution over the diagonal elements $q_{kk},\,k=1,\dots,p$. The standard Bartlett decomposition of Equation \eqref{eq:qdistdiag} assigns their squared values a Gamma distribution with the shape parameter numerator $\nu+p-k$, where $p-k$ is the number of non-zero entries below the diagonal in column $k$ of $\bLambda$. When inducing sparsity on $\bLambda$, some entries of $\bQ$ are set to given values to respect the zero constraints, resulting in the loss of degrees of freedom. 
Therefore, we propose using the following distribution:
\begin{equation*}
  q_{kk}^2\given \bZ \sim \mathrm{Ga}\left(\frac{\nu + z_k}{2},\, \frac{1}{2\cdot \psi_{kk}^2}\right), \quad k=1,\dots,p,
\end{equation*}
where the degrees of freedom are adjusted for the overall number of free entries in the $k$-th column $z_k$, as induced by the sparsity pattern in $\bZ$. This implies the following joint distribution over the diagonal elements of the Cholesky factor:
\begin{equation}
\label{eq:sbqdistdiag}
  \pi_\bQ^d\lrnd\textrm{diag}(\bQ)\rrnd=\prod_{k=1}^p \mathrm{Ga}\left(q_{kk}^2\,\left|\,\frac{\nu + z_k}{2},\, \frac{1}{2\cdot \psi_{kk}^2}\right.\right)\cdot 2\cdot q_{kk},
\end{equation}
where $2\cdot q_{kk}$ is the Jacobian of the transformation.

Conditional on the diagonal elements, we can define the distributions of the off-diagonal free entries in each column $\bq_{k,\calZ_k},\,1\leq k< p$. 
Under the standard Bartlett decomposition, the auxiliary off-diagonal entries of $\bB$ are independent. The entries of $\bq_k$, however, are generally correlated conditionally on $q_{kk}$ for a non-diagonal scale matrix $\bS$. We therefore define the free entries from their Gaussian conditional distribution given the constrained entries.
\begin{equation}
\label{eq:sbqdistoffdiag} 
\begin{aligned}
    \pi_{\bq_k}^o&\lrnd\bq_k\given\bZ,\, \bQ_{1:k-1},\, q_{kk}\rrnd=\pi_{\bq_{k,\bar{\calZ}_k}}\lrnd \bq_{k, \bar{\calZ}_k}\given\bZ,\, \bQ_{1:k-1},\, q_{kk}\rrnd\cdot \pi_{\bq_{k, \calZ_k}}\lrnd\bq_{k, \calZ_k}\given q_{kk},\,\bq_{k, \bar{\calZ}_k}\rrnd=\\
    &=\prod_{j\in\bar{\calZ_k}}\delta_{q^*_{jk}\lrnd\bQ_{1:k-1}, q_{kk}\rrnd}\lrnd q_{jk}\rrnd\cdot
    \Norm_{z_k} \lrnd \mathbf{q}_{k,\calZ_k}\,\left| \, \bmu_c\lrnd q_{kk},\,\bPsi_k,\,\bq_{k, \bar{\calZ}_k}\rrnd,\, \bSigma_c\lrnd\bPsi_k\rrnd\right.\rrnd,
    \end{aligned}
\end{equation}
where $\bmu_c(\cdot)$ and $\bSigma_c(\cdot)$ are the conditional mean vector and covariance matrix resulting from the multivariate Gaussian in Equation \eqref{eq:qdistoffdiag}, where $\bPsi_k$ collects $\psi_{kk}$, $\bpsi_k$ and $\bPsi_{kk}$. Denoting $\bm m_k=\frac{q_{kk}}{\psi_{kk}}\bpsi_k$ and $\bV_k=\bPsi_{kk}\bPsi_{kk}^{\top}$ as the marginal mean vector and variance-covariance matrix of the off-diagonal elements of the Bartlett decomposition given in Equation \eqref{eq:qdistoffdiag}, we have:
\begin{equation*}
    \begin{aligned}
        &\bmu_c\lrnd q_{kk}, \bPsi_k, \bq_{k,\bar{\calZ}_k}\rrnd=\bm m_{\calZ_k}+\bV_{\calZ_k\bar{\calZ}_k}\bV_{\bar{\calZ}_k\bar{\calZ}_k}^{-1}\lrnd\bq_{k,\bar{\calZ}_k}-\bm m_{\bar{\calZ}_k}\rrnd,\\
        &\bSigma_c\lrnd \bPsi_k\rrnd=\bV_{\calZ_k\calZ_k}-\bV_{\calZ_k\bar{\calZ}_k}\bV_{\bar{\calZ}_k\bar{\calZ}_k}^{-1}\bV_{\bar{\calZ}_k\calZ_k}.
    \end{aligned}
\end{equation*}

Substituting the distributions given by Equations \eqref{eq:sbqdistdiag} and \eqref{eq:sbqdistoffdiag} into the joint distribution of Equation \eqref{eq:sparsedens} yields a distribution over the Cholesky factors of $p\times p$ sparse positive definite matrices adhering to the sparsity pattern given by $\bZ$. Given its Bartlett-inspired specification, we denote it as $\pi_{\bQ\given\bZ}^{\text{OSB}}(\cdot\given \nu,\, \bPsi):\calL_p(\bZ)\rightarrow \bbR^+$, where OSB stands for Ordered Sparse-Bartlett. In practice, we define the distribution induced on $\bLambda=\mathbf{Q}\mathbf{Q}^{\top}$ as:
\begin{equation}
\bLambda\given\bZ  \sim \mathrm{OSB}_p(\nu,\,\bS,\,\bZ),
\end{equation}
whenever:
\begin{equation}
\bLambda=\mathbf{Q}\mathbf{Q}^{\top},\quad \bQ\given\bZ  \sim \pi^{\text{OSB}}_{\bQ|\bZ}(\nu,\,\bPsi).
\end{equation}

The induced OSB distribution admits an explicit density on the free elements of $\bLambda$, and the general derivation is given in Section \ref{app:OSBDens} of the Appendix. However, the case $\bS=\psi^2\cdot\IdentityMat_p$ is particularly interesting as it yields:
\begin{equation}
\label{eq:osb_scalar_scale_density}
\begin{aligned}
    \pi_{\bLambda\given\bZ}^{\mathrm{OSB}}
    (\bLambda\given\nu,\,\psi)
    &=\frac{|\bLambda|^{(\nu-2)/2}}{2^{p\cdot\nu/2+z}\cdot\pi^{z/2}\cdot\psi^{p\cdot\nu+2\cdot z}
        \cdot\prod_{k=1}^p\Gamma\left(\frac{\nu+z_k}{2}\right)}\cdot\exp\left\{-\frac{\operatorname{tr}(\bLambda)-R_{\bZ}\lrnd\bCf(\bLambda)\rrnd}{2\cdot\psi^2}\right\},
\end{aligned}
\end{equation}
for $\bLambda\in\calP_p\lrnd\calG_{\bZ}\rrnd$, where $R_{\bZ}(\bQ)=\sum_{k=1}^{p-1}\sum_{j\in\bar{\calZ}_k}q_{jk}^2$ and $z=\sum_{k=1}^pz_k$.
This expression clarifies the adjustment $\nu+z_k$ in the diagonal specification. Indeed, the division by the Jacobian reduces the diagonal powers to $q_{kk}^{\nu-2}$, whose product is $|\bLambda|^{(\nu-2)/2}$.
It also identifies the main distinction from the corresponding $\calG$-Wishart kernel: the OSB construction penalizes the squared free Cholesky entries, whereas the $\calG$-Wishart kernel additionally penalizes the squared constrained entries.
Note that for a complete graph $\bZ=\boldsymbol{1}_{p\times p}$ we have $z_k=p-k$ and no constrained entries, so that $R_{\bZ}(\bQ)=0$. Therefore, this construction recovers the Wishart distribution with conventional degrees of freedom $\nu+p-1$ exactly. 
Furthermore, if $\calG_{\bZ}$ is chordal and the current variable ordering is a perfect elimination ordering, then every constrained Cholesky entry is zero and $R_{\bZ}(\bQ)=0$. In the scalar-scale case, the OSB distribution therefore coincides with the corresponding $\calG$-Wishart distribution with the closed-form normalizing constant under chordal graphs \citep{Letac2007AOS}. Independent gamma-distributed diagonal precision entries are instead obtained for a diagonal $\bZ$. In general, however, the OSB distribution presents an implicit dependence on $R_\bZ(\bQ)$, which depends on the variable ordering. This motivates the permutation-averaged specification introduced in the following section.

\subsection{Ordering invariance}

The Bartlett decomposition underlying the standard Wishart distribution of Section \ref{subsec:bartlett} is equivariant with respect to simultaneous permutations of the rows and columns of the precision matrix. Specifically, if $\bLambda\sim \calW(\nu,\bS)$ and $\bD\in \calD_p$ is a $p\times p$ permutation matrix, then $\bLambda^{\bD}=\bD\bLambda\bD^{\top}$
satisfies:
\begin{equation}
\bLambda^{\bD} \sim \calW(\nu,\,\bS^{\bD}),\quad \bS^{\bD}=\bD\bS\bD^{\top},
\end{equation}
highlighting how, up to the corresponding permutation of the scale matrix, the Wishart construction does not depend on the arbitrary ordering of the variables.
This property is not automatically inherited by $\mathrm{OSB}_p(\nu,\,\bS,\,\bZ)$. Indeed, since the sparsity encoded by $\bZ$ is imposed through the Cholesky factor column by column, the induced distribution on $\bLambda$ depends on the variable ordering not just through a corresponding permutation in the scale and sparsity matrices $\bS$ and $\bZ$. That is, if $\bLambda\sim\mathrm{OSB}_p(\nu,\,\bS,\,\bZ)$ then $\bLambda^{\bD}$ is not generally distributed as $\mathrm{OSB}_p(\nu,\,\bS^{\bD},\,\bZ^{\bD})$, as shown by the counterexample in Section \ref{app:osb_order_dependence} of the Appendix.
Therefore, two equivalent representations of the same graph obtained by permuting rows and columns may lead to different prior distributions on the precision matrix.
Such a dependence on variable ordering induced by Cholesky-based representations is well known, and has practical consequences when no natural ordering is available \citep{rothman2008sparse, pourahmadi2011covariance}.

To remove this dependence, we propose to marginalize such a distribution over all possible random orderings of the variables. Let $\bD\in\calD_p$ be a $p\times p$ permutation matrix. Conditionally on $\bD$, we can introduce a permuted precision matrix as one distributed according to the OSB with permuted scaling and sparsity matrices:
\begin{equation}
\bLambda^{\bD}\given \bD,\bZ \sim \mathrm{OSB}_p(\nu,\,\bD\bS\bD^{\top},\,\bD\bZ\bD^{\top}),
\end{equation}
The resulting precision matrix can then be mapped back to the original variable ordering via the inverse permutation as:
\begin{equation}
\bLambda=\bD^{\top}\bLambda^{\bD}\bD.
\end{equation}
We define as Sparse-Bartlett (SB) the distribution induced on $\bLambda$ after marginalizing the OSB with respect to a uniformly distributed permutation matrix $\bD$ in $\calD_p$. In short, we denote the SB prior as
\begin{equation}
\label{eq:SparseBartlet}
\bLambda\sim \mathrm{SB}_p(\nu,\,\bS,\,\bZ)
\end{equation}
when referring to the following hierarchical representation:
\begin{equation}
\label{eq:SBHier}
\begin{aligned}
    &\bLambda=\bD^{\top}\bLambda^{\bD}\bD,\qquad \bLambda^{\bD}\given \bD,\bZ\sim \mathrm{OSB}_p(\nu,\,\bD\bS\bD^{\top},\,\bD\bZ\bD^{\top})\\
    &\bD\sim \mathrm{Unif}(\calD_p).
\end{aligned}
\end{equation}
Related permutation-averaging strategies have, for example, been used to construct order-insensitive Cholesky-based covariance estimators
\citep{zheng2017cholesky}. In our setting, the averaging over
$\calD_p$ yields the following permutation-equivariance property.
\begin{prop}[Permutation equivariance]
\label{prop:PE}
Let $\bLambda\sim\mathrm{SB}_p(\nu,\mathbf S,\bZ)$ and let $\bP\in\calD_p$ be
any permutation matrix. Then
\begin{equation*}
    \bP\bLambda\bP^\top\sim\mathrm{SB}_p\left(\nu,\,\bP\mathbf S\bP^\top,\,\bP\bZ\bP^\top\right).
\end{equation*}
\end{prop}
\begin{proof}
From the definition of the S-Bartlett prior, let
$\bLambda=\bD^\top\bLambda^{\bD}\bD$ and
\begin{equation*}
\bLambda^{\bD}\mid\bD\sim\mathrm{OSB}_p\lrnd\nu,\,\bD\bS\bD^\top,\,
\bD\bZ\bD^\top
\rrnd, \qquad
\bD\sim\mathrm{Unif}(\calD_p).
\end{equation*}
For a fixed permutation matrix $\bP$, define
$\widetilde{\bD}=\bD\bP^\top$.
Since right multiplication by $\bP^\top$ is a bijection of
$\calD_p$, $\widetilde{\bD}$ is also uniformly distributed
over $\calD_p$. Moreover, we have that:
\begin{equation*}
    \bD\bS\bD^\top=
\widetilde{\bD}(\bP\bS\bP^\top)\widetilde{\bD}^{\top},
\qquad\bD\bZ\bD^\top=\widetilde{\bD}(\bP\bZ\bP^\top)\widetilde{\bD}^{\top},
\end{equation*}
The result therefore follows directly from the definition of the
S-Bartlett, indeed:
\begin{equation*}
\bP\bLambda\bP^\top=\widetilde{\bD}^{\top}\bLambda^{\bD}\widetilde{\bD}
\end{equation*}
with:
\begin{equation*}
\bLambda^{\bD}\mid\widetilde{\bD}\sim\mathrm{OSB}_p\lrnd\nu,\,\widetilde{\bD}(\bP\bS\bP^\top)\widetilde{\bD}^{\top},\,
\widetilde{\bD}(\bP\bZ\bP^\top)\widetilde{\bD}^{\top}
\rrnd, \qquad
\tilde{\bD}\sim\mathrm{Unif}(\calD_p).
\end{equation*}
\end{proof}
Thus, although each conditional OSB component depends on a particular ordering, marginalizing over the uniformly distributed ordering yields a prior that is permutation-equivariant and does not depend on an arbitrary labeling of the variables.

\section{Estimation via MCMC}
\label{sec:Estimation}

The proposed distribution can be used as a prior for any positive definite matrix adhering to a given sparsity pattern. However, its most natural application is in the context of Bayesian GGMs, in which inference on the precision matrix $\bLambda$ of a multivariate Gaussian outcome is sought. In this setting, the sparsity matrix $\bZ$ is also typically unknown, and its elements must be explicitly modeled as random variables. We achieve complete inference through the following hierarchical model:
\begin{equation}
\label{eq:priormod}
\begin{aligned}
    &\mathbf{Y}_i\given\bLambda\, \sim\, \Norm_p(\bzero,\, \bLambda^{-1}), \quad i = 1, \dots , n, \\  
    &\bLambda\given\bZ\, \sim\, \mathrm{SB}_p(\nu,\, \bS,\, \bZ),\\
    &z_{jk} \sim Ber(\pi_{jk}), \quad 1\leq k<j\leq p,
\end{aligned}    
\end{equation}
where we assume that the data have been centered\footnote{An explicit mean model can be included without affecting the construction.} and $z_{jk}$ are a-priori independent Bernoulli indicators with probability of being $1$ equal to $\pi_{jk}$ \citep{george1997approaches}.

For posterior computation, we keep $\bD$ as a latent variable and express the hierarchy of Equation \eqref{eq:SBHier} down to the ordered Cholesky factor $\tilde{\bQ}$ as: 
\begin{equation}
\label{eq:ordered_model}
\begin{aligned}
    &\bLambda=\bD^{\top}\tilde{\bQ}\tilde{\bQ}^{\top}\bD,\qquad \tilde{\bQ}\given\bD,\,\bZ\, \sim\,
    \pi^{\text{OSB}}_{\bQ|\bZ^{\bD}}(\nu,\,\bPsi^{\bD}),\\
    &\bD\sim \mathrm{Unif}(\calD_p).
\end{aligned}
\end{equation}
where:
\begin{equation} 
    \bZ^{\bD}:=\bD\bZ\bD^{\top}, \qquad
    \bS^{\bD}:=\bD\bS\bD^{\top}=\bPsi^{\bD}{\bPsi^{\bD}}^{\top}.
\end{equation} 
This specification allows direct sampling of the elements of the ordered Cholesky factor $\tilde{\bQ}$. However, sampling is more convenient in the augmented space of the full lower triangular matrix $\tilde{\bB}$, so the dimension of the continuous parameter space remains fixed across all sparsity patterns. Specifically, conditionally on $\bZ$ and $\bD$, we write $\tilde{\bB}\given\bD,\,\bZ\sim \pi_{\bB\given\bZ^{\bD}}\lrnd \nu\rrnd$ to denote the combination of the following two independent distributions:
\begin{equation}
\label{eq:SBBprior}
    {\tilde{b}^2_{kk}}\given\bZ^{\bD}\,\sim\, \mathrm{Ga}\lrnd\frac{\nu+z^{\bD}_{k}}{2},\,\frac{1}{2}\rrnd,
    \qquad
    \tilde{b}_{jk}\sim\Norm(0,1),
\end{equation}

where $z^{\bD}_{k}:=\sum_{j=k+1}^pz^{\bD}_{jk}$. In the following, $\pi_{\bB\given\bZ^{\bD}}$ denotes the density of \eqref{eq:SBBprior} with respect to the elements of $\tilde{\bB}$, i.e. including the Jacobian $2\cdot\tilde{b}_{kk}$ of the transformation from $\tilde{b}_{kk}^2$ to $\tilde{b}_{kk}$.
The corresponding sparse Cholesky factor, marginally distributed as $\tilde{\bQ}\sim \pi^{\text{OSB}}_{\bQ|\bZ^{\bD}}(\nu,\,\bPsi^{\bD})$ in Equation \eqref{eq:sbqdistoffdiag}, is then obtained deterministically as $\tilde{\bQ}=\tilde{\bQf}_{\bZ^{\bD}}^*\lrnd\tilde{\bB}\rrnd$, column by column for $k=1,\dots,p$:
\begin{equation}
    \label{eq:trasf}
    \tilde{q}_{jk}=\begin{cases}
        \psi^{\bD}_{kk}\cdot \tilde{b}_{kk}, & j=k,\\
        q^*_{jk}\lrnd\tilde{\bQ}_{1:k-1},\, \tilde{q}_{kk}\rrnd, & j\in\bar{\calZ}^{\bD}_{k},\\
        \lsq\bmu_c\lrnd \tilde{q}_{kk},\,\bPsi^{\bD}_{k},\,\tilde{\bq}_{k,\bar{\calZ}^{\bD}_{k}}\rrnd+\bSigma_c\lrnd\bPsi^{\bD}_{k}\rrnd^{1/2}\tilde{\bb}_{k, \calZ^{\bD}_{k}}\rsq_j, & j\in\calZ^{\bD}_{k},
    \end{cases}
\end{equation}
where $\calZ^{\bD}_{k}$ and $\bar{\calZ}^{\bD}_{k}$ are the sets of free and constrained rows of column $k$ under $\bZ^{\bD}$, $\tilde{\bb}_{k,\calZ^{\bD}_{k}}$ collects the corresponding elements of $\tilde{\bB}$, $\bSigma_c(\cdot)^{1/2}$ is a fixed square root of $\bSigma_c(\cdot)$, and the dependence on $\bPsi^\bD$ is left implicit to facilitate the presentation.
This produces the following augmented hierarchical representation of the model in Equation \eqref{eq:priormod}:
\begin{equation}
\label{eq:priorfullmod}
\begin{aligned}
    &\mathbf{Y}_i\given\bLambda\, \sim\, \Norm_p\lrnd\bzero,\, \bLambda^{-1}\rrnd, \quad i = 1, \dots , n, \\  
    &\bLambda=\bD^\top\tilde{\bQf}_{\bZ^{\bD}}^*\lrnd\tilde{\bB}\rrnd\tilde{\bQf}_{\bZ^{\bD}}^*\lrnd\tilde{\bB}\rrnd^{\top}\bD,\quad \tilde{\bB}\given\bD, \bZ\, \sim\, \pi_{\bB\given\bZ^\bD}(\nu),\\
    &\bD\sim \mathrm{Unif}(\calD_p),\qquad z_{jk} \sim Ber(\pi_{jk}), \quad 1\leq k<j\leq p,
\end{aligned}    
\end{equation}
in which the unknowns to be estimated are $\tilde{\bB}$, $\bZ$, and $\bD$. The MCMC algorithm we propose alternates three Metropolis-Hastings (MH) updates: one for $\tilde{\bB}$ alone, and two joint updates of $\tilde{\bB}$ with $\bZ$ and with $\bD$, respectively.

\paragraph{$\tilde{\bB}\given \bY, \bZ,\bD$.} 
The matrix $\tilde{\bB}$ is updated element-wise through consecutive Metropolis steps. We choose an element-by-element proposal distribution $g_{\tilde{\bB}}\lrnd\cdot\given \tilde{\bB}\rrnd$ such that:
\begin{equation*}
    g_{\tilde{\bB}}\lrnd \tilde{b}_{jk}^{\dagger}\given \tilde{\bB}\rrnd=\begin{cases}
        g_d\lrnd\tilde{b}_{kk}^{\dagger}\given \tilde{b}_{kk}\rrnd\qquad & j=k\\
        g_o\lrnd \tilde{b}_{jk}^{\dagger}\given \tilde{b}_{jk}\rrnd\qquad & k<j\leq p
    \end{cases}
\end{equation*}
with $g_d(\cdot\given b)$ having support on $\bbR_+$ and $g_o(\cdot\given b)$ on $\bbR$. 
Each proposed update defines a new matrix $\tilde{\bB}^{\dagger}$, implying an updated re-ordered precision matrix:
\begin{equation*}
    \bLambda^{\dagger}=\bD^\top\tilde{\bQf}_{\bZ^{\bD}}^*\lrnd\tilde{\bB}^{\dagger}\rrnd\tilde{\bQf}_{\bZ^{\bD}}^*\lrnd\tilde{\bB}^{\dagger}\rrnd^{\top}\bD.
\end{equation*}
The proposal is then accepted or rejected according to the Metropolis-Hastings acceptance probability based on the likelihood and on the prior density of $\tilde{\bB}$ in Equation \eqref{eq:SBBprior}, i.e.:
\begin{equation*}
    \alpha\lrnd \tilde{b}_{jk}\rrnd=\min\left\lbrace
    1,\;
    \frac{f_{\bY}\lrnd\bY\given\bLambda^{\dagger}\rrnd\cdot \pi_{\bB\given\bZ^{\bD}}\lrnd\tilde{\bB}^{\dagger}\rrnd
    \cdot g_{\tilde{\bB}}\lrnd \tilde{b}_{jk}\given \tilde{\bB}^{\dagger}\rrnd}{
    f_{\bY}\lrnd\bY\given\bLambda\rrnd\cdot \pi_{\bB\given\bZ^{\bD}}\lrnd\tilde{\bB}\rrnd
    \cdot g_{\tilde{\bB}}\lrnd \tilde{b}_{jk}^{\dagger}\given \tilde{\bB}\rrnd}
    \right\rbrace,
\end{equation*}
with $f_{\bY}\lrnd\bY\given\bLambda\rrnd =\prod_{i=1}^n\Norm_p\lrnd\by_i\given \bzero_p, {\bLambda}^{-1}\rrnd$.
In our particular implementation, we use Gaussian random-walk proposals that are centered at the current value for the off-diagonal elements $\tilde{b}_{jk}, k<j\leq p$:
\begin{equation}
    \tilde{b}_{jk}^{\dagger}\sim \Norm\lrnd \tilde{b}_{jk},\,\sigma_o^2\rrnd,
\end{equation}
while for the diagonal ones they are on the log scale $\tilde{b}_{kk}, k=1,\dots,p$:
\begin{equation}
    \log {\tilde{b}_{kk}^{\dagger}}\sim \Norm\lrnd \log \tilde{b}_{kk},\,\sigma_d^2\rrnd.
\end{equation}
Note that under such a proposal scheme for the diagonal elements, the acceptance probability must also include the Jacobian term $\frac{\tilde{b}_{kk}^{\dagger}}{\tilde{b}_{kk}}$ induced by sampling $\log\lrnd\tilde{b}_{kk}\rrnd$ rather than $\tilde{b}_{kk}$.
Moreover, whenever proposing a new value in column $k^*$, only the elements of columns $k=k^*,\dots,p$ of $\tilde{\bQf}^*_{\bZ^{\bD}}(\tilde{\bB})$ are affected, allowing efficient re-evaluation of the quantities involved in the MH-Ratio.

\paragraph{$(\tilde{\bB}, \bZ)\given \bY, \bD$.}
Consider an edge at position $(j,k)$, $j>k$, in the current ordering. Since the elements of $\bZ$ are binary random variables, the derivation of a valid Bernoulli Gibbs update of $z_{jk}$ for fixed $\bY,\tilde{\bB},\bD$ would be trivial. However, the two conditional distributions of $\tilde{b}_{jk}$ for different values of $z$  can have little overlap. Let us write $z=z^{\bD}_{jk}$ and $b=\tilde b_{jk}$, the two corresponding elements in $\bZ$ and $\tilde{\bB}$. When $z=0$, the likelihood is constant in $b$, and its full conditional is just a $\Norm(0,1)$. When $z=1$, the data can concentrate $b$ in a narrow region, which might be located in a low-density region of the original $\Norm(0,1)$. Therefore, a draw of $z$ conditional on the given $b$ may give a very small probability of switching from the inactive to the active state (say \textit{birth}) and vice versa (say \textit{death}). This causes poor mixing of the posterior chain, with the indicator that can remain in one state for many iterations even when both states have appreciable marginal posterior probability.

In order to make such a move acceptable, we propose accompanying a move in $z$ with a corresponding change in $\tilde{b}$. We visit the ordered pairs $j>k$ in random order and, for each pair, we propose $z^\dagger=1-z$ (birth if $z=0$ and death if $z=1$), update the symmetric entry of $\bZ^{\bD}$ accordingly, and propose a new value $b^{\dagger}$ for the corresponding coefficient.
As a suitable proposal for the coefficient update, we could consider its full conditional given the proposed $z^{\dagger}$. In the death case, $b$ does not appear in the likelihood and is just $\Norm(0,1)$ distributed. In the birth case, the Normal prior must be combined with its likelihood contribution. Since this does not yield a convenient analytical solution, we restrict the derivation to the contribution in the current column $k$. Under this restriction, we obtain a convenient Normal proposal, with updated mean and variance, and hence:
\[
 b^\dagger\sim
 \begin{cases}
   \Norm(0,1), & z=1,\, z^\dagger=0 \quad\text{(death)},\\
   \Norm\lrnd \eta_{jk},\,\tau_{jk}^{-1}\rrnd, & z=0, \,z^\dagger=1 \quad\text{(birth)}.
 \end{cases}
\]
The mean $\eta_{jk}$ and precision $\tau_{jk}$ for the \textit{birth} proposal are given in Equation~\eqref{eq:g1} of Section~\ref{app:propb} of the Appendix.

Let us denote with $\bLambda^{\dagger}$ and ${z^{\bD}_k}^{\dagger
}$ the precision matrix and number of active elements in column $k$ resulting from the newly proposed pair $(b^{\dagger},z^{\dagger})$ in positions $(j,k)$ of $\tilde{\bB}$ and $\bZ^{\bD}$.  Write $\pi^{\bD}_{jk}$ for the prior edge probability of pair $(j,k)$ in the current ordering.
In case of a birth move $(0, b)\rightarrow (1,b^{\dagger})$, the acceptance ratio is:
\begin{equation}
\label{eq:edge_birth_ratio}
 \alpha_{01}=\min\lcur 1, \frac{f_{\bY}\lrnd\bY\given\bLambda^{\dagger}\rrnd\cdot \pi^{\bD}_{jk}\cdot \chi_{\nu+{z^{\bD}_k}^{\dagger}}^2\lrnd \tilde{b}_{kk}^2\rrnd\cdot\Norm\lrnd b^{\dagger}\given 0,\, 1\rrnd}{
    f_{\bY}\lrnd\bY\given\bLambda\rrnd\cdot \lrnd1- \pi^{\bD}_{jk}\rrnd\cdot\chi_{\nu+z^{\bD}_k}^2\lrnd \tilde{b}_{kk}^2\rrnd\cdot \Norm\lrnd b^{\dagger}\given \eta_{jk},\,\tau_{jk}^{-1}\rrnd}\rcur,
\end{equation}
where the deterministic flip on $z$ has proposal probability one in both directions and contributes no Jacobian, while the prior of the inactive $b$ cancels with its proposal density. The acceptance probability for the \textit{death} move can then be obtained by inverting the numerator and denominator of Equation \eqref{eq:edge_birth_ratio}.
Note that this expression uses the exact likelihood, including all changes propagated to later columns by the sparse completion, but only columns $k,\ldots,p$ can require recomputation.

\paragraph{$(\tilde{\bB},\,\bD)\given\bY,\,\bZ$.} 
A proposed permutation at fixed $\tilde{\bB}$ can change both the column counts that determine the diagonal priors and the precision matrix entering the likelihood. Such a strategy easily turns out to be highly inefficient and yields poor mixing. 
We therefore propose the ordering and the augmented coefficients jointly, via a sequential update:
\begin{equation*}
    (\tilde{\bB},\,\bD)^{\dagger}\given \bY,\,\bZ=\lrnd\tilde{\bB}^{\dagger}\given \bY,\,\bZ,\,\bD^{\dagger}\rrnd\cdot \lrnd\bD^{\dagger}\given \bY,\,\bZ\rrnd,
\end{equation*} 
so that the random move on $\bD$ can be accompanied by a convenient change in $\tilde{\bB}$. 
In particular, given the proposed ordering $\bD^\dagger$, the active coefficients are transformed deterministically to preserve $\bLambda$ \citep{liu2000generalised, dutta2014markov}, while the inactive coefficients are drawn from their prior.

Choose two distinct positions $r$ and $s$ uniformly at random and let $\mathbf{P}_{rs}$ be the matrix that exchanges them. The proposed ordering is
\begin{equation}
    \bD^{\dagger}=\mathbf{P}_{rs}\bD.
\end{equation}
The transposition is its own inverse, so the ordering proposal is symmetric and preserves the uniform prior on $\calD_p$.
Express the current precision $\bLambda$ in the proposed ordering,
\begin{equation}
    \bLambda^{\bD^{\dagger}}=\bD^{\dagger}\bLambda\lrnd\bD^{\dagger}\rrnd^{\top},
\end{equation}
and take its lower Cholesky factor $\tilde{\bQ}^{\dagger}$.
Given $\bD^{\dagger}$, we propose a new augmented matrix $\tilde{\bB}^{\dagger}$ so that the current value of $\bLambda=\bD^\top\tilde{\bQf}_{\bZ^{\bD}}^*\lrnd\tilde{\bB}\rrnd\tilde{\bQf}_{\bZ^{\bD}}^*\lrnd\tilde{\bB}\rrnd^{\top}\bD$ is preserved. 
Inverting the map in Equation~\eqref{eq:trasf} on its active coordinates, i.e. those such that $z^{\bD^{\dagger}}_{jk}=1$, gives
\begin{equation*} 
    \tilde{\bB}^{\dagger}_{\bZ^{\bD^{\dagger}}}={\left(\tilde{\bQf}^*_{\bZ^{\bD^{\dagger}}}\right)}^{-1}\lrnd\tilde{\bQ}^{\dagger}\rrnd,
\end{equation*} 
where the active coordinates include the diagonal. The set of inactive elements $\tilde{\bB}^{\dagger}_{\overline\bZ^{\bD^{\dagger}}}$, i.e. those for which $z^{\bD^{\dagger}}_{jk}=0$, does not contribute in any way to the construction of the corresponding sparse-Cholesky factor and is proposed independently from $\Norm(0,1)$.
The acceptance probability of such a Metropolis update includes the contribution of all components of the posterior, among which are the likelihood and the priors, the random proposal distribution, and the Jacobian of the deterministic transformation from $\tilde{\bB}_{\bZ^{\bD}}$ to $\tilde{\bB}_{\bZ^{\bD^{\dagger}}}^{\dagger}$. Since $\tilde{\bB}_{\bZ^{\bD^{\dagger}}}^{\dagger}$ has been constructed in such a way that $\bLambda$ is unchanged, the likelihood cancels from the Metropolis ratio. Furthermore, the random proposal on $\bD$ is symmetric and the proposals of the inactive elements in $\tilde{\bB}^{\dagger}_{\overline\bZ^{\bD^{\dagger}}}$ cancel with the corresponding priors. Hence, the final MH ratio reduces to:
\begin{equation}
    \alpha^{\tilde{\bB},\bD}=\min\lcur 1,\,\frac{\pi_{\bB_{\bZ^{\bD^{\dagger}}}\given\bZ^{\bD^{\dagger}}}\lrnd\tilde{\bB}_{\bZ^{\bD^{\dagger}}}^{\dagger}\rrnd
    }{
    \pi_{\bB_{\bZ^{\bD}}\given\bZ^{\bD}}\lrnd\tilde{\bB}_{\bZ^{\bD}}\rrnd
    }\cdot\left|\frac{\partial \bB^{\dagger}_{\bZ^{\bD^{\dagger}}}}{\partial \bB_{\bZ^{\bD}}}\right|\rcur,
\end{equation}
where $\left|\frac{\partial \bB^{\dagger}_{\bZ^{\bD^{\dagger}}}}{\partial \bB_{\bZ^{\bD}}}\right|$ is the Jacobian of the above-mentioned transformation. In Section \ref{app:jacobianB} of the Appendix, we show that the MH-ratio of this move is:
\begin{equation} 
    \alpha^{\tilde{\bB},\bD}=\min\lcur 1,\,\frac{\pi_{\bB_{\bZ^{\bD^{\dagger}}}\given\bZ^{\bD^{\dagger}}}\lrnd\tilde{\bB}_{\bZ^{\bD^{\dagger}}}^{\dagger}\rrnd
    }{
    \pi_{\bB_{\bZ^{\bD}}\given\bZ^{\bD}}\lrnd\tilde{\bB}_{\bZ^{\bD}}\rrnd
    }\cdot\frac{\prod_{k=1}^p\lrnd\psi^{\bD}_{kk}\rrnd^{z^{\bD}_k+2}\cdot\left|\bSigma_c\lrnd\bPsi^{\bD}_k\rrnd\right|^{1/2}\cdot \tilde{b}_{kk}^{z^{\bD}_k+1}}{\prod_{k=1}^p\lrnd\psi^{\bD^{\dagger}}_{kk}\rrnd^{z^{\bD^{\dagger}}_k+2}\cdot\left|\bSigma_c\lrnd\Psi^{\bD^{\dagger}}_k\rrnd\right|^{1/2}\cdot \lrnd{\tilde{b}^{\dagger}_{kk}}\rrnd^{z^{\bD^{\dagger}}_k+1}}\rcur.
\end{equation}
For $\bS=\psi^2\IdentityMat_p$, the Jacobian on the active coordinates reduces to
\begin{equation*}
    \left|
    \frac{\partial \tilde{\bB}^{\dagger}}{\partial \tilde{\bB}}\right|=\frac{\prod_{k=1}^p \tilde{b}_{kk}^{z^{\bD}_k+1}}{\prod_{k=1}^p \lrnd{\tilde{b}^{\dagger}_{kk}}\rrnd^{z^{\bD^{\dagger}}_k+1}}.
\end{equation*}

\paragraph{Missing data.}
When some entries of the outcomes are missing, we partition each observation as $\by_i=(\by_i^{o},\by_i^{m})$ into its observed and missing components. The missing values are treated as additional unknowns and are updated at each iteration through a Gibbs step from their full conditional distribution, which for the Gaussian model in Equation \eqref{eq:priormod} is
\begin{equation*}
    \by_i^{m}\given\by_i^{o},\bLambda\sim\Norm\lrnd-\bLambda_{mm}^{-1}\bLambda_{mo}\by_i^{o},\,\bLambda_{mm}^{-1}\rrnd,
\end{equation*}
where $\bLambda_{mm}$ and $\bLambda_{mo}$ are the blocks of $\bLambda$ corresponding to the missing and observed components of $\by_i$. All other updates are then performed on the completed data.

\section{Simulations}
\label{sec:sim}
We conduct a simulation study with three main objectives: (i) recovery of the true sparsity pattern, (ii) overall estimation of the underlying precision matrix $\bm{\Lambda}^*$, (iii) predictive performance for incomplete data. 
We consider outcomes of sizes $p\in \lbrace25, 50\rbrace$ and sample size $n \in \lbrace 50, 100\rbrace$, and investigate two different sparsity patterns of the underlying $\bLambda^*$: banded matrices with band of width $w= 1$; random sparsity pattern with sparsity proportions of $\alpha\in\lbrace 0.25, 0.5, 0.75\rbrace$, named rand$_\alpha$. Each configuration is further considered under two data availability settings: a complete-data setting and a missing-data setting in which 10\% of the observations are randomly held out and treated as missing to assess the predictive performance of the competing methods in the presence of missing data. Overall, this results in 32 simulation scenarios.

In the case of the banded matrices, we initially build a matrix $\bLambda$ with diagonal elements equal to 1 and non-zero off-diagonal elements to $-0.999/(2\cdot w)$ in order to ensure positive definiteness, and then rescale it into $\bLambda^*$ to ensure that the corresponding $\bSigma^* = \lrnd\bLambda^*\rrnd^{-1}$ has diagonal elements all equal to $1$.
In the case of random sparsity matrices, these are generated from the $\calG$-Wishart prior as implemented in \cite{mohammadi2019bdgraph}. 
Each scenario is replicated for $N_{\text{sim}} = 50$ times.
The prior setting is that of Equation \eqref{eq:priormod} with $\nu=3, \bS=\IdentityMat_p$ and all $\pi_{j,k}=0.5$. The MCMC algorithm ran for 25,000 iterations, with a burn-in of 19,000 and a thinning of 3, therefore retaining 2,000 iterations for posterior inference.

Whenever possible, our proposal is compared with the results obtained with: (i) the $\calG$-Wishart weighted proposal algorithm (WWA) by \cite{Willem}, with the same prior setting as our S-Bartlett to allow for a fair comparison of the methods; 
and (ii) the frequentist CLIME method by \cite{cai2011constrained}. Note that for the missing-data scenarios, we adapted the original WWA implementation, which was designed for complete data, to accommodate missing observations. In contrast, the CLIME implementation available in the \texttt{clime} R package does not support missing data and was therefore applied only to complete-data scenarios.

To summarise the results, we report the sensitivity in the recovery of the true zero elements in $\bm{\Lambda}^*$, the specificity in the recovery of the true non-zero elements in $\bm{\Lambda}^*$, and the Matthews Correlation Coefficient (MCC), which yields a high score if the model performs well across all four quadrants of the confusion matrix and remains reliable even when the dataset classes are heavily imbalanced \citep{chicco2020advantages}. Then, we show the KL-discrepancy between $\hat{\bm{\Lambda}}$ and $\bm{\Lambda}^*$ \citep{raymaekers2023cellwise} to measure how well the true precision is recovered as a whole. Finally, we use the Continuous Ranked Probability Score (CRPS) by \cite{Gneiting2007} to assess the predictive ability. 

\begin{table}[H]
\centering
\caption{Sensitivity, specificity and MCC obtained by averaging across replicates for all simulation scenarios in the complete-data setting by each model competitor.}
\label{sim:main_res_nomiss}
\adjustbox{max width=\textwidth}{
\begin{tabular}{lll|ccc|ccc|ccc}
  \toprule
  & & & \multicolumn{3}{c}{CLIME} & \multicolumn{3}{c}{$\calG$-Wishart} & \multicolumn{3}{c}{S-Bartlett} \\
    \midrule
 Scenario & $n$ & $p$ & Sens. & Spec. & MCC & Sens. & Spec. & MCC & Sens. & Spec. & MCC\\
\midrule
 \multirow{4}{*}{band$_1$} & 50 & 25 & 0.94 & 0.96 & 0.72 & 0.94 & 0.99 & 0.76 & 0.96 & 1.00 & 0.80\\
   & 50 & 50 & 0.97 & 0.95 & 0.72 & 0.90 & 1.00 & 0.52 & 0.94 & 1.00 & 0.61\\
  & 100 & 25 & 0.95 & 0.96 & 0.75 & 0.97 & 1.00 & 0.87 & 0.98 & 1.00 & 0.89 \\
   & 100 & 50 & 0.98 & 0.94 & 0.75 & 0.96 & 1.00 & 0.68 & 0.97 & 1.00 & 0.77\\
   \cline{2-12}
  \multirow{4}{*}{rand$_{0.25}$} & 50 & 25 & 0.72 & 0.34 & 0.06 & 0.78 & 0.43 & 0.19 & 0.80 & 0.43 & 0.20\\
   & 50 & 50 & 0.74 & 0.30 & 0.04 & 0.72 & 0.39 & 0.10 & 0.75 & 0.38 & 0.13\\
   & 100 & 25 & 0.73 & 0.34 & 0.07 & 0.81 & 0.50 & 0.28 & 0.83 & 0.50 & 0.30\\
   & 100 & 50 & 0.72 & 0.32 & 0.04 & 0.75 & 0.44 & 0.17 & 0.78 & 0.43 & 0.19\\
    \cline{2-12}
  \multirow{4}{*}{rand$_{0.50}$} & 50 & 25 & 0.73 & 0.42 & 0.16 & 0.86 & 0.44 & 0.34 & 0.87 & 0.45 & 0.35\\
   & 50 & 50 & 0.76 & 0.32 & 0.10 & 0.80 & 0.38 & 0.21 & 0.82 & 0.38 & 0.24\\
   & 100 & 25 & 0.72 & 0.44 & 0.17 & 0.90 & 0.52 & 0.45 & 0.91 & 0.52 & 0.47\\
   & 100 & 50 & 0.74 & 0.37 & 0.11 & 0.84 & 0.44 & 0.31 & 0.87 & 0.43 & 0.34\\
    \cline{2-12}
  \multirow{4}{*}{rand$_{0.75}$} & 50 & 25 & 0.74 & 0.57 & 0.29 & 0.93 & 0.49 & 0.48 & 0.93 & 0.48 & 0.48\\
   & 50 & 50 & 0.80 & 0.41 & 0.22 & 0.88 & 0.41 & 0.33 & 0.90 & 0.41 & 0.36\\
   & 100 & 25 & 0.69 & 0.64 & 0.31 & 0.95 & 0.57 & 0.59 & 0.95 & 0.57 & 0.60\\
   & 100 & 50 & 0.78 & 0.49 & 0.26 & 0.92 & 0.48 & 0.47 & 0.93 & 0.48 & 0.49\\
\bottomrule
\end{tabular}
}
\end{table}

\subsection{Simulation results: recovery of the precision matrix}
\begin{figure}[ht]
    \centering
  \includegraphics[width = 0.99\textwidth]{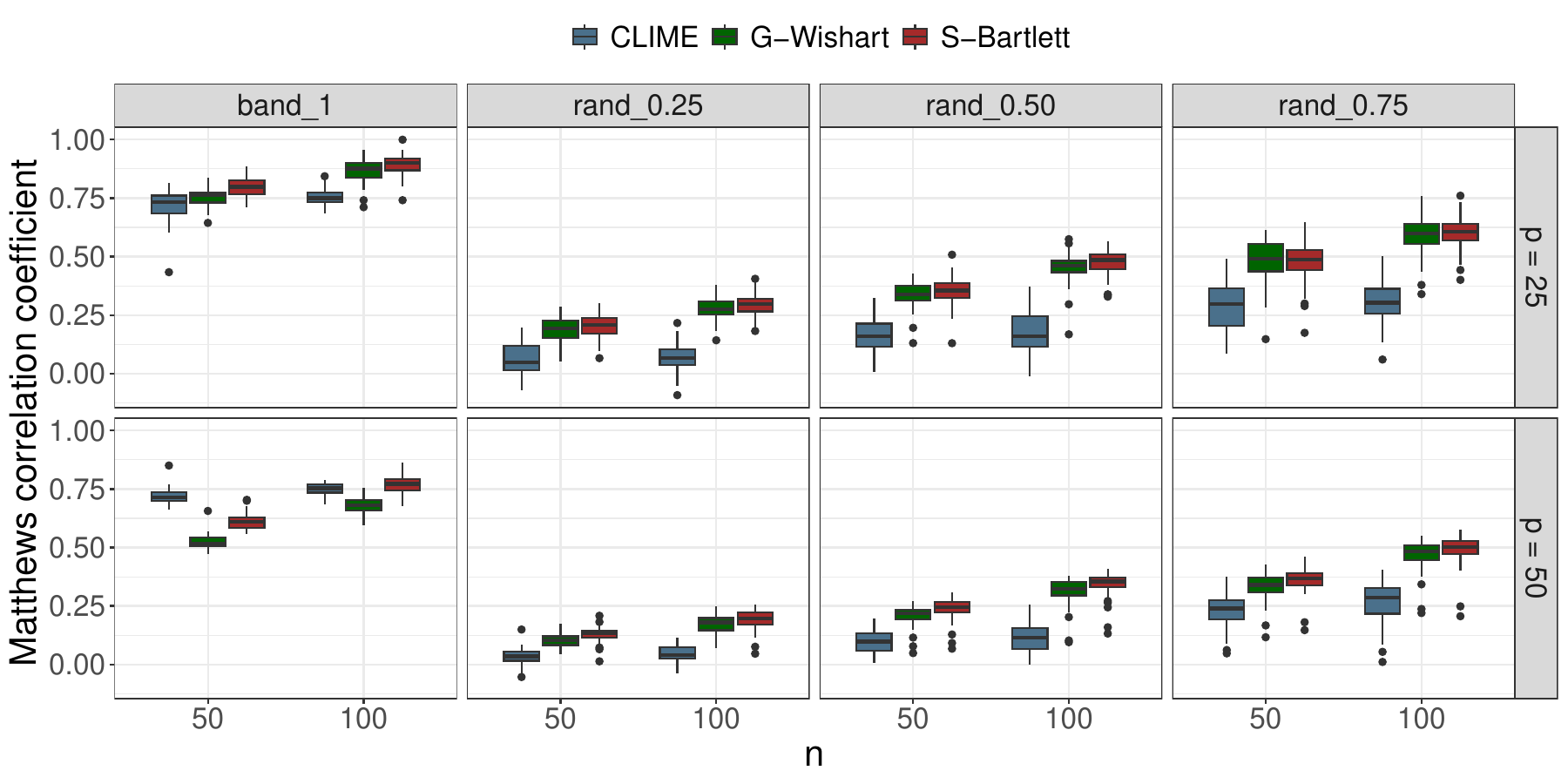}
    \caption{Estimated Matthews correlation coefficient (MCC) in all scenarios with complete-data for CLIME, $\calG$-Wishart and the S-Bartlett models, by varying the outcome dimension $p$ (rows) and type of sparsity pattern in $\bLambda$ (cols).}
    \label{fig:sim_mcc}
\end{figure}

We first assess the ability of the competing methods to recover the underlying sparsity pattern, considering the sensitivity (proportion of correctly identified zero entries), specificity (proportion of correctly identified non-zero entries), and Matthews Correlation Coefficient (MCC). The final sparsity pattern is obtained by averaging the sampled adjacency matrices $\bm Z^{(\ell)}$, $\ell=1,\ldots,L$, over the retained MCMC iterations and setting $\hat z_{jk}=0$ whenever the corresponding posterior inclusion probability is below 0.5. Table~\ref{sim:main_res_nomiss} reports the average performance across the 50 simulation replicates for each scenario, while Figure~\ref{fig:sim_mcc} shows the corresponding distributions of the MCC across replicates. Overall, recovery generally improves with the sample size and becomes more challenging as the dimensionality increases.

In the banded scenarios, both Bayesian approaches achieve very high specificity, indicating an almost perfect recovery of the non-zero entries of the true precision matrix. The differences in MCC therefore mainly reflect their ability to correctly identify zero entries and avoid spurious connections. S-Bartlett achieves the highest average MCC in three out of four configurations, consistently improving upon the G-Wishart across all settings. The improvement is particularly evident for $p=50$. These differences are also reflected in Figure~\ref{fig:sim_mcc}, where S-Bartlett exhibits higher median MCC values in three out of four configurations, with a particularly clear separation from the G-Wishart again for $p=50$. CLIME exhibits a different trade-off, generally attaining high sensitivity but lower specificity, and consequently a more stable MCC across configurations. It outperforms S-Bartlett only in the most challenging banded setting, with $n=p=50$. 

The random-sparsity scenarios provide a more demanding assessment, as the randomly generated precision matrices contain a less structured arrangement of non-zero entries, including potentially weak connections that are difficult to distinguish from zeros at the considered sample sizes. Both Bayesian approaches substantially outperform CLIME, whose MCC remains comparatively low across all configurations. More importantly, S-Bartlett achieves an average MCC that is never lower than that of the $\calG$-Wishart, with improvements in all configurations but one, although generally modest in absolute terms. These differences are accompanied by an equal or higher sensitivity under S-Bartlett, while specificity remains virtually unchanged between the two Bayesian methods. The distributions in Figure~\ref{fig:sim_mcc} further support this result: although the two Bayesian approaches exhibit substantial overlap, particularly for $p=25$, S-Bartlett generally attains comparable or higher median MCC values. The advantage again becomes more apparent for $p=50$. This is a noteworthy result considering that the random precision matrices are generated from the $\calG$-Wishart distribution, which represents the correctly specified model for the corresponding competitor. Thus, S-Bartlett remains competitive under misspecification and achieves a modest but systematic improvement in the average recovery of the underlying graph, despite relying on a different prior specification.

\begin{figure}[ht]
    \centering
    \includegraphics[width=0.95\linewidth]{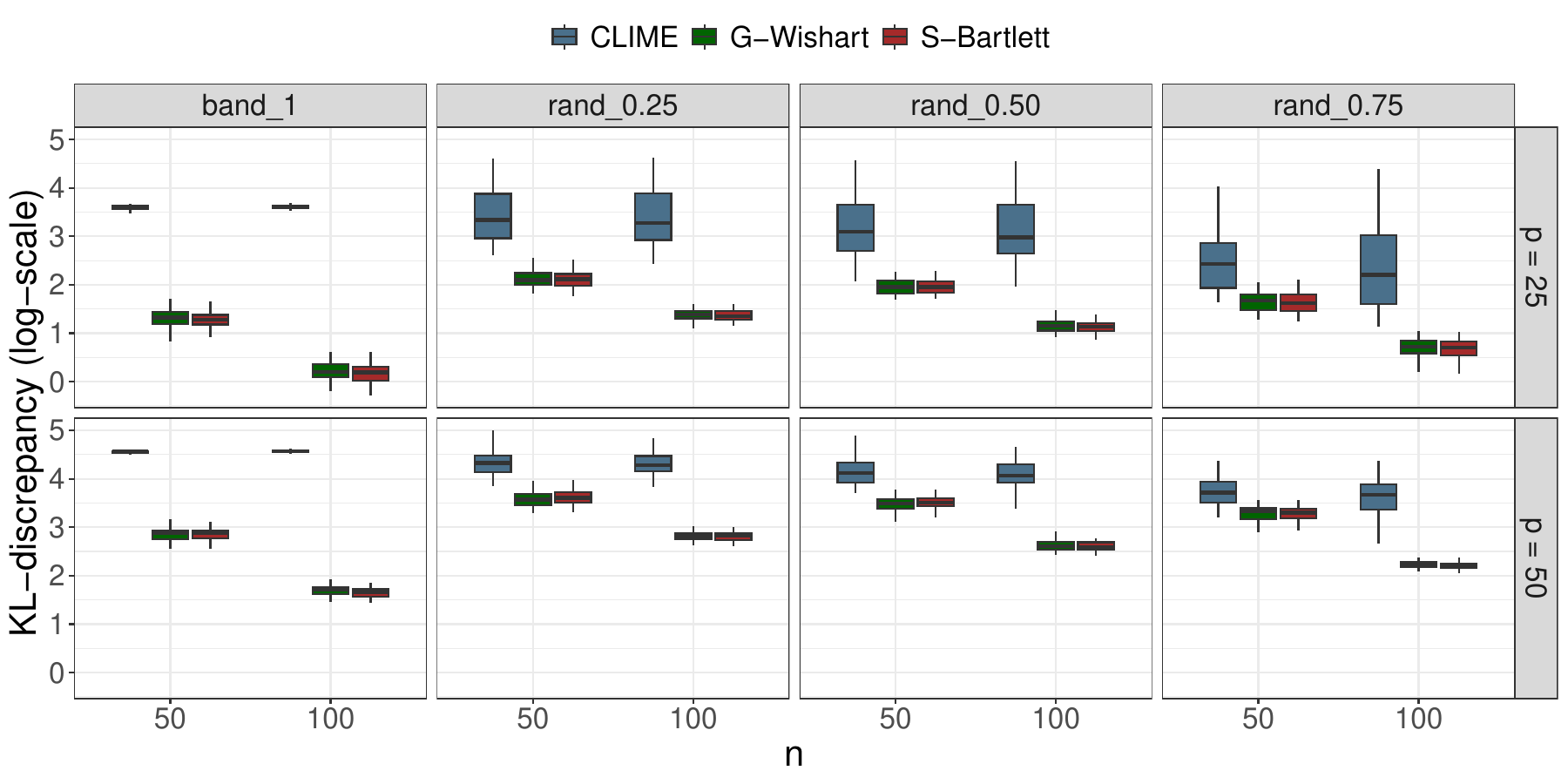}
    \caption{Estimated KL-discrepancies by CLIME, $\calG$-Wishart and S-Bartlett models for all scenarios with complete data by varying the outcome dimension $p$ (rows) and type of sparsity pattern in $\bLambda$ (cols).}
    \label{fig:sim_compKL}
\end{figure}

We next investigate whether the improvements in graph recovery are accompanied by differences in the estimation of the precision matrix as a whole. Figure~\ref{fig:sim_compKL} reports the KL-discrepancies between the estimated and true precision matrices across all simulation scenarios. As expected, the discrepancy generally decreases with the sample size and with the sparsity of the underlying matrix, while increasing with the outcome dimension. CLIME exhibits substantially larger discrepancies than both Bayesian approaches, particularly in the banded scenarios, and also displays greater variability across replicates in several random-sparsity settings. In contrast, S-Bartlett and the $\calG$-Wishart achieve remarkably similar KL-discrepancies throughout the considered scenarios. In particular, the improvements in graph recovery observed for S-Bartlett are not accompanied by any appreciable loss in the overall estimation of $\bm\Lambda^*$. This is an important aspect of the comparison, as it indicates that the proposed approach can improve the identification of the underlying sparsity structure while retaining the estimation accuracy of the $\calG$-Wishart benchmark.

\subsection{Simulation results: predictive performance}
Finally, we assess the predictive performance of the two Bayesian approaches in the presence of missing observations. Table~\ref{tab:compare_crpsnormalrandom} reports the average Continuous Ranked Probability Score (CRPS) computed over the 10\% of observations randomly held out from the data, with lower values indicating better predictive distributions. CLIME is excluded from this comparison, as its available implementation does not accommodate missing observations. S-Bartlett achieves a lower CRPS than the $\calG$-Wishart in all configurations considered. Although the differences are relatively small in absolute terms, their consistency across sparsity patterns, sample sizes and outcome dimensions provides evidence of a systematic predictive advantage. The largest improvements are observed for the smaller sample size, particularly in the rand$_{0.50}$ and rand$_{0.75}$ scenarios, whereas the differences are comparatively modest in the banded settings. Both methods generally benefit from larger sample sizes and exhibit lower CRPS values for $p=50$ than for $p=25$.

Overall, the predictive results complement the findings on graph recovery. S-Bartlett consistently provides at least comparable, and often slightly better, predictive performance than the $\calG$-Wishart, while achieving equal or improved accuracy in recovering the underlying sparsity pattern. Importantly, these improvements are obtained without compromising the estimation of the precision matrix as a whole, as demonstrated by the similar KL-discrepancies. 

\begin{table}[ht]
    \centering
    \caption{Average CRPS obtained by the $\calG$-Wishart and the proposed
    S-Bartlett in the 10\% missing-data setting.}
    \label{tab:compare_crpsnormalrandom}
    
    \renewcommand{\arraystretch}{1.15}
    \setlength{\tabcolsep}{7pt}
    
    \begin{tabular}{lll|cccc}
        \toprule
       Model & $n$ & $p$ & band$_1$ & rand$_{0.25}$ & rand$_{0.50}$ & rand$_{0.75}$\\
        \midrule
        \multirow{4}{*}{$\calG$-Wishart} & 50 & 25 & 0.238 & 0.259 & 0.289 & 0.370 \\
        & 50 & 50 & 0.205 & 0.220 & 0.255 & 0.321 \\
        & 100 & 25 & 0.230 & 0.233 & 0.274 & 0.340 \\
        & 100 & 50 & 0.189 & 0.194 & 0.228 & 0.290 \\
        \cline{2-7}
        \multirow{4}{*}{S-Bartlett} & 50 & 25 & 0.235 & 0.255 & 0.285 & 0.364 \\
        & 50 & 50 & 0.202 & 0.215 & 0.249 & 0.315\\
        & 100 & 25 & 0.228 & 0.231 & 0.271 & 0.338 \\
        & 100 & 50 & 0.187 & 0.191 & 0.226 & 0.287 \\
        \bottomrule
    \end{tabular}
\end{table}

\section{Application} \label{sec:application}
In this section, we test and compare the $\calG$-Wishart and the proposed S-Bartlett on real data to evaluate possible differences expanding beyond the simulation study. Specifically, we consider data from Section 4.2 of \cite{mohammadi2015bayesian} that has also been used to test the WWA in the seminal paper by \cite{Willem}. 
The data consist of gene expressions in B-lymphocyte cells from $n = 60$ individuals that have been quantile-normalized to marginally follow a standard Gaussian distribution. We use a dataset consisting of the first $p = 50$ most variable gene expressions, and the full dataset with $p=100$. We also randomly remove $10\%$ of the entries and treat them as additional parameters to be recovered within the Bayesian estimation routine to compare the predictive performance of the two methods. The number of iterations, burn-in, thinning, and prior parameters are the same as in the simulation study of Section \ref{sec:sim}. 


\subsection{Results}
\label{subsec:genes}

\begin{table}
    \centering
    \caption{Summary of the results: average CRPS, estimated sparsity in $\hat{\bm{Z}}$, posterior mean (95\% credible interval) of the number of edges, and adjusted Rand index between the $\hat{\bZ}$ estimated by the $\calG$-Wishart and by the S-Bartlett, by varying the outcome dimension.}
    \begin{tabular}{ll|cccc}
    \toprule
         & Model &  CRPS & Sparsity (\%) & N. of edges & ARI\\
         \midrule
        \multirow{2}{*}{$p = 50$} & $\calG$-Wishart & 0.448 & 93.7 & 223 (203, 246) & \multirow{2}{*}{0.888}\\
        & S-Bartlett & 0.432 & 94.2 & 212 (189, 236) & \\
        \cmidrule{2-6}
        \multirow{2}{*}{$p = 100$} & $\calG$-Wishart & 0.494 & 91.0 & 1078 (1022, 1142) & \multirow{2}{*}{0.620}\\
        & S-Bartlett & 0.467 & 93.1 & 1011 (945, 1080) & \\
        \bottomrule
    \end{tabular}
    \label{tab:res_tab1}
\end{table}

Table \ref{tab:res_tab1} summarizes the results obtained by the $\calG$-Wishart and S-Bartlett priors for $p=50$ and $p=100$. The comparison considers the average CRPS over the 10\% of observations artificially removed from the dataset, the estimated sparsity of the adjacency matrix $\hat{\bZ}$, the average number of non-zero edges (with corresponding 95\% credible intervals), and the Adjusted Rand Index (ARI) measuring the agreement between the two estimated adjacency matrices $\hat{\bZ}$, each seen as a partition of the pairs $(j,k)$ into edges and non-edges.

A first result concerns predictive performance. S-Bartlett systematically achieves lower CRPS values than the $\calG$-Wishart prior, with scores of 0.432 versus 0.448 for $p=50$, and 0.467 versus 0.494 for $p=100$. These results indicate a consistently more accurate reconstruction of the missing observations under S-Bartlett, with the difference becoming slightly more pronounced as the dimensionality increases.


For $p=50$, the thresholded estimate $\hat{\bZ}$ of the S-Bartlett contains slightly fewer edges than the $\calG$-Wishart (71 against 77), while for $p=100$ the difference is larger (343 against 446 edges). The two estimated dependence structures also differ in which edges are selected. Indeed, the ARI is 0.888 for $p=50$, indicating substantial agreement between the two estimated partitions, but decreases to 0.620 when $p=100$, revealing considerably greater discrepancies. This suggests that the two approaches may identify substantially different dependence patterns, particularly in the higher-dimensional setting. The cellwise differences between the estimated adjacency matrices are further illustrated in Figures \ref{fig:compgene50} and \ref{fig:compgene100} of the Appendix, which provide a direct comparison of the selected edges under the two approaches. We also examine the posterior distribution of the number of edges across the retained MCMC iterations. Unlike the sparsity measure reported above, which refers to the final adjacency matrix $\hat{\bZ}$ obtained by thresholding the posterior inclusion probabilities at 0.5, this quantity is computed separately at each of the 2000 retained iterations as the number of entries equal to one in the sampled adjacency matrix $\bZ$. The S-Bartlett has a lower posterior mean number of edges than the $\calG$-Wishart in both settings, with 212 (189--236) against 223 (203--246) for $p=50$ and 1011 (945--1080) against 1078 (1022--1142) for $p=100$, although the credible intervals overlap. The greater sparsity of the S-Bartlett is therefore visible in the whole posterior distribution over graph configurations and not only in the thresholded estimate.

\begin{figure}[ht]
    \centering
    \begin{subfigure}[b]{.48\textwidth}
        \centering
        \includegraphics[width = .99\textwidth]{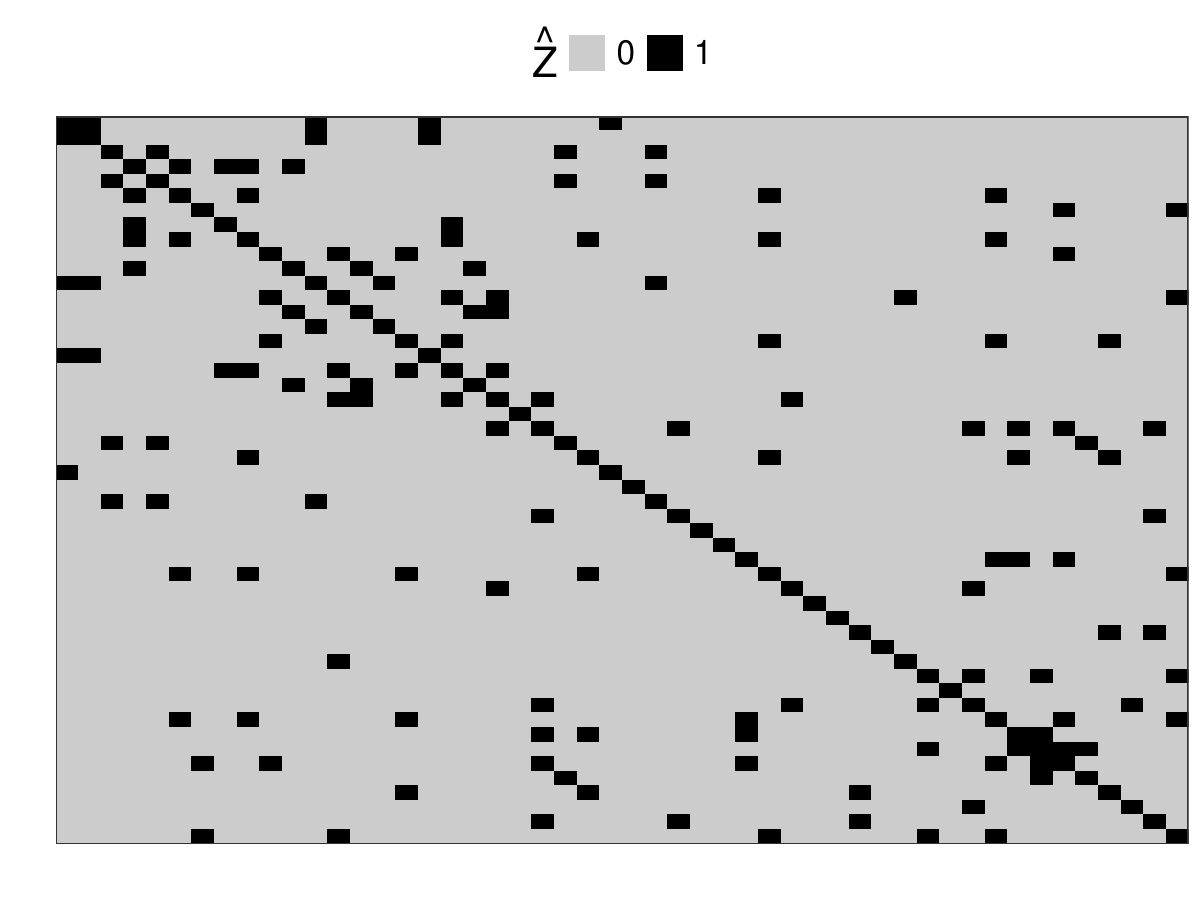}
        \caption{}
        \label{fig:estZ_p50}
    \end{subfigure}
    \begin{subfigure}[b]{.48\textwidth}
        \centering
        \includegraphics[width = .99\textwidth]{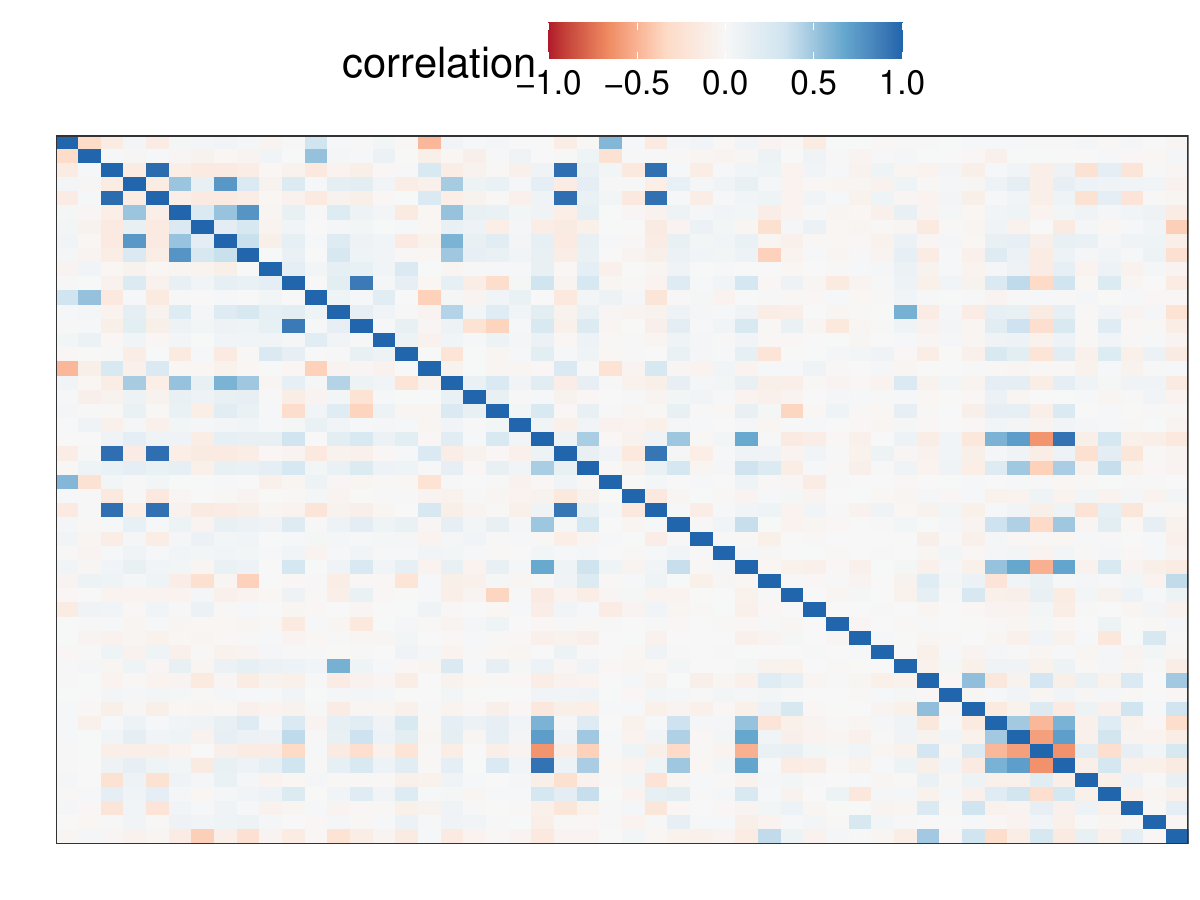}
        \caption{}
        \label{fig:estL_p50}
    \end{subfigure}
    \begin{subfigure}[b]{.48\textwidth}
        \centering
        \includegraphics[width = .99\textwidth]{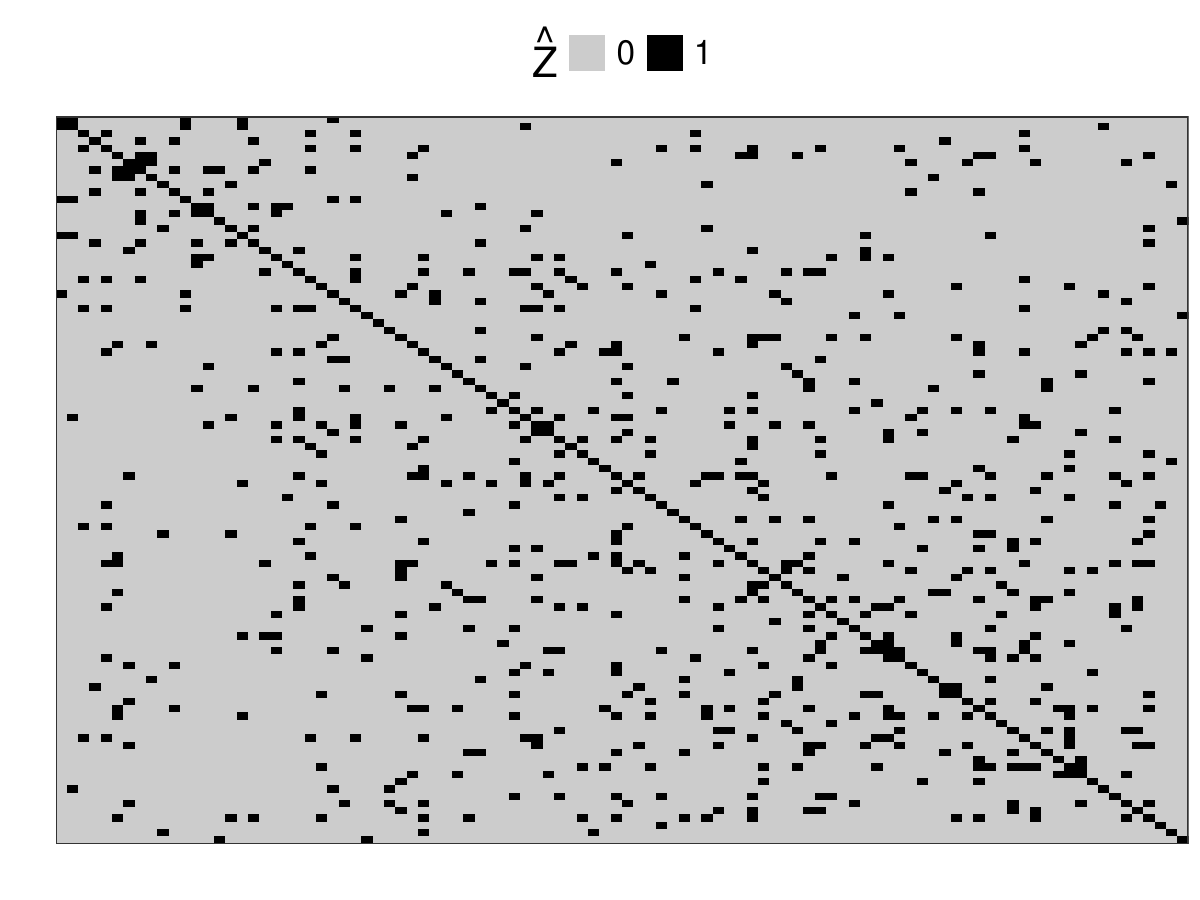}
        \caption{}
        \label{fig:estZ_p100}
    \end{subfigure}
    \begin{subfigure}[b]{.48\textwidth}
        \centering
        \includegraphics[width = .99\textwidth]{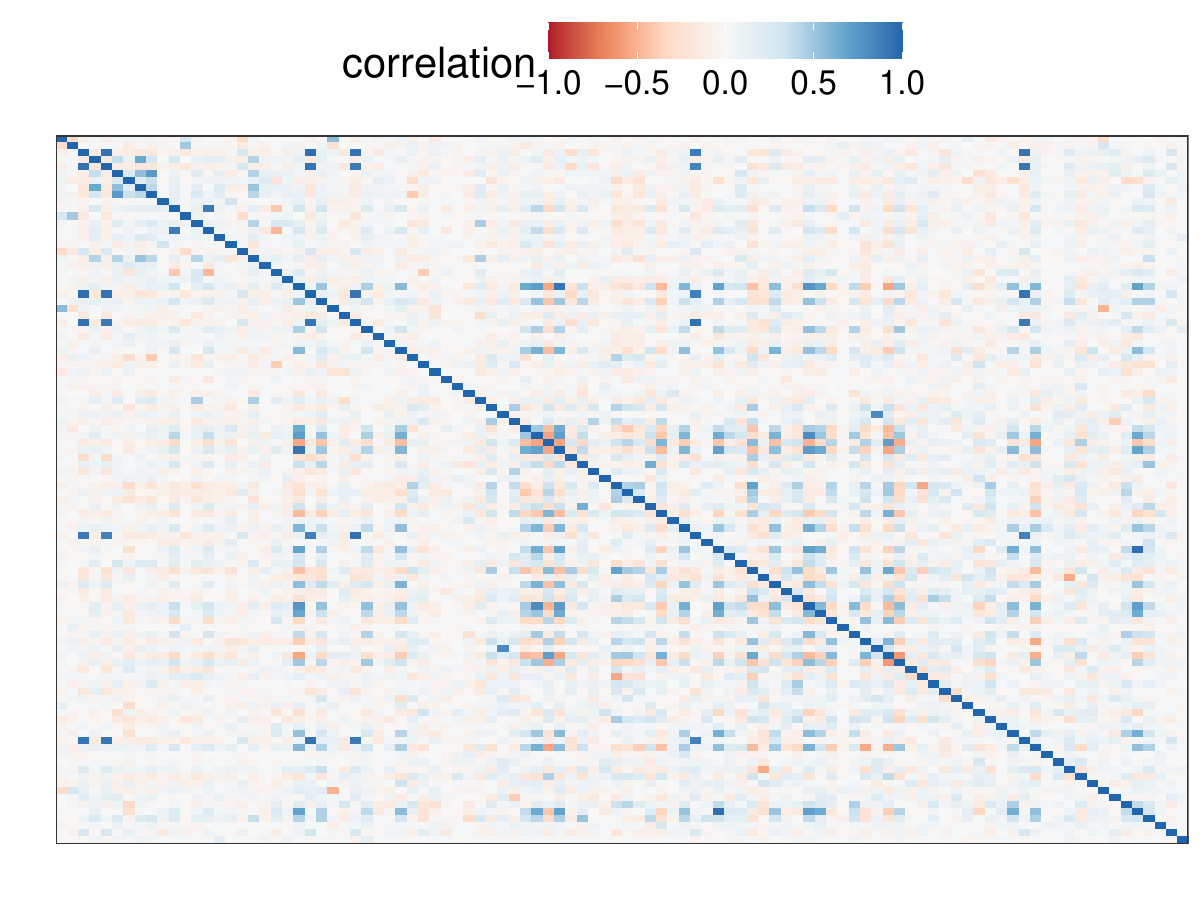}
        \caption{}
        \label{fig:estL_p100}
    \end{subfigure}
    \caption{Estimated adjacency and correlation matrices by the S-Bartlett for $p = 50$ (a-b) and $p = 100$ (c-d).}
    \label{fig:gene_estimates}
\end{figure}
Figure \ref{fig:estZ_p50} and Figure \ref{fig:estZ_p100} show the final estimated $\hat{\bZ}$ by the S-Bartlett for $p = 50$ and $p = 100$, respectively. These figures are paired with Figures \ref{fig:estL_p50} and \ref{fig:estL_p100}, which display the estimated correlation matrix obtained by transforming the inverse of the estimated precision matrix, $\hat{\bm\Sigma}=\hat{\bm\Lambda}^{-1}$, into its corresponding correlation matrix. Overall, the estimated dependence structure is characterized by a prevalence of relatively weak pairwise correlations, accompanied by a number of more pronounced positive and negative associations. Some localized concentrations of stronger correlations can be observed, suggesting the presence of groups of genes whose expression levels tend to vary together across individuals. These patterns may reflect shared regulatory mechanisms or related biological functions, although the estimated correlations also account for indirect associations arising through other genes in the network. Notably, the correlation structure does not appear to be organized into clearly separated blocks, but rather exhibits a more heterogeneous pattern of dependencies, with a limited number of genes showing more extensive associations. 

\section{Conclusive remarks}\label{sec:conclusion}
We have proposed a Cholesky construction for priors on positive-definite precision matrices with arbitrary sparsity patterns. Given an undirected graph $\calG$ and an ordering of its vertices, the construction recursively determines the constrained entries of the Cholesky factor so that each missing edge corresponds to a zero in the precision matrix. The choice of distributions for the free entries remains open: any proper specification on their respective supports induces a normalized prior on the precision matrix, providing flexibility in prior specification without requiring a separate normalization step for each graph.

We adapt the Bartlett decomposition to specify the distributions of the free entries, yielding the \textit{Ordered Sparse-Bartlett} (OSB)
distribution. Notably, we have shown that it recovers the Wishart and $\calG$-Wishart distributions for a complete and chordal graph, respectively. Averaging the OSB uniformly over all variable orderings yields the order-invariant \textit{Sparse-Bartlett} (SB) distribution, as proved in Proposition \ref{prop:PE}.

When the graph is unknown, we combine the SB prior with Bernoulli edge indicators and develop a Metropolis-within-Gibbs sampler for joint posterior inference on the graph and the precision matrix. Under the SB prior, graph updates avoid numerical evaluation of graph-specific normalizing constants and the sampler explores variable orderings through a move that preserves the current precision matrix. Therefore, the likelihood cancels from its acceptance ratio, improving mixing and reducing the computational burden.

In the complete-data simulations, the SB attained an MCC for the zero-entries equal to or higher than that of the $\calG$-Wishart in all scenarios and higher than that of CLIME in all but one. At the same time, it provides comparable Kullback--Leibler discrepancies in estimating the precision matrix as a whole. For randomly held-out entries, the SB attained a lower mean CRPS than the $\calG$-Wishart in both the simulations and the gene expression study.
In the latter, this predictive improvement was accompanied by sparser
estimated graphs, hence considering a less complex inter-relationship structure across the multivariate elements.

A natural direction for future work is to use the SB prior to model conditional dependence among latent Gaussian effects in multivariate generalized linear mixed models. Extending the approach to counts and other non-Gaussian outcomes in this way would require substantial modifications to the MCMC sampler. Further research could examine in greater depth the theoretical properties of both the SB prior and the underlying Cholesky construction, exploring alternative distributions for the free entries of the Cholesky factor.




\paragraph*{Declaration of Generative AI Use}
The authors used ChatGPT (OpenAI; GPT-6 Astra) to refine the prose and \LaTeX{} formatting, and identify potentially relevant references. The authors also used Claude (AnthropicAI; Opus 5.5) to revise and debug portions of the code for data simulation and model fitting. The authors reviewed and revised the AI-assisted material, verified the originality and accuracy of the submitted content, checked the code and references, and reviewed the tool's terms of use for suitability for publication. The authors take full responsibility for the manuscript and the results reported therein.

\bibliographystyle{abbrvnat}
\bibliography{biblio}

\clearpage
\newpage
\appendix

\section{Derivation of the OSB density on $\mathbf{\Lambda}$}
\label{app:OSBDens}
Let $z=\sum_{k=1}^p z_k$, with $\calZ_p=\emptyset$ and $z_p=0$.
Throughout, densities on $\calP_p(\calG_{\bZ})$ are understood with respect to Lebesgue measure on the $p+z$ free coordinates, counting each symmetric off-diagonal element once:
\begin{equation*}
    \prod_{k=1}^p d\lambda_{kk}\cdot
    \prod_{k=1}^{p-1}\prod_{j\in\calZ_k}d\lambda_{jk}.
\end{equation*}
For $\bLambda\in\calP_p(\calG_{\bZ})$, let $\bQ$ be its unique lower-triangular Cholesky factor with positive diagonal.
Write $\bmu_{c,k}$ and $\bSigma_{c,k}$ for the conditional Gaussian mean and covariance specified above, evaluated at $q_{kk}$ and the constrained entries of column $k$, and define:
\begin{equation*}
    \mathbf{r}_k=\bq_{k,\calZ_k}-\bmu_{c,k}.
\end{equation*}

The change of variables from the free Cholesky coordinates $\bQ_{\bZ}$ to the free precision coordinates $\bLambda_{\bZ}$ requires the evaluation of the absolute Jacobian determinant of:
\begin{equation*}
    \bLambda_{\bZ}=\bCf^{-1}_{\bZ}\lrnd\bQ_\bZ\rrnd=\bQf_{\bZ}^*(\bQ_\bZ)\bQf_{\bZ}^*(\bQ_\bZ)^{\top}=\bQ^*{\bQ^*}^{\top}.
\end{equation*}
Exploiting the lower-triangular structure of $\bQ^*$, in each column $k=1,\dots,p$, we have $z_k+1$ non-zero entries that are obtained as:
\begin{equation*}
    \lsq\bQ^*{\bQ^*}^{\top}\rsq_{jk}=\lsq\bQ^*{\bQ^*}^{\top}\rsq_{kj}=\sum_{t=1}^kq^*_{jt}\cdot q^*_{kt}=\begin{cases}
        \sum_{t=1}^{k-1}q^{*}_{jt}\cdot q^{*}_{kt}+ {q^{*}_{kk}}^2 \qquad &j=k\\
        \sum_{t=1}^{k-1}q^{*}_{jt}\cdot q^{*}_{kt} + q^{*}_{jk}\cdot q^{*}_{kk} \qquad &j\in\calZ_k\\
        0 \qquad &\text{otherwise}.
    \end{cases}
\end{equation*}
Deriving column after column, we have that:
\begin{equation*}
    \frac{\partial\lsq\bQ^*{\bQ^*}^{\top}\rsq_{jk}}{\partial q^*_{\ell k}}=\begin{cases}
        2\cdot q^*_{kk} \qquad &\ell=j=k\\
        q^*_{kk} \qquad &\ell=j\in\calZ_k\\
        q^*_{jk} \qquad &\ell=k,\,j\in\calZ_k\\
        0 \qquad &\text{otherwise},
    \end{cases}
\end{equation*}
which implies a lower-triangular structure for $\frac{\partial\lsq\bQ^*{\bQ^*}^{\top}\rsq_{\cdot k}}{\partial \bq^*_{k}}$, which therefore has determinant:
\begin{equation*}
    \left| \frac{\partial\lsq\bQ^*{\bQ^*}^{\top}\rsq_{\cdot k}}{\partial \bq^*_{k}}\right|=2\cdot {q^*_{kk}}^{z_k+1}.
\end{equation*}
Arranging the Jacobian of subsequent columns one after the other, we end up with a block-lower-triangular matrix, whose determinant can be easily evaluated as the product of the determinants on the diagonal blocks. Hence, we have that the absolute determinant is:
\begin{equation*}
    \left| \frac{\partial\bQ^*{\bQ^*}^{\top}}{\partial \bQ^*}\right|=\prod_{k=1}^p\left| \frac{\partial\lsq\bQ^*{\bQ^*}^{\top}\rsq_{\cdot k}}{\partial \bq^*_{k}}\right|=2^p\cdot \prod_{k=1}^p{q^*_{kk}}^{z_k+1},
\end{equation*}
Therefore, the change of variables from the free Cholesky coordinates to the free precision coordinates has an absolute Jacobian determinant:
\begin{equation*}
    J_{\calG_{\bZ}}(\bQ_\bZ)=2^p\cdot\prod_{k=1}^p q_{kk}^{z_k+1}.
\end{equation*}
Dividing the joint density of the free Cholesky coordinates by this Jacobian yields
\begin{equation}
\label{eq:osb_precision_density}
\begin{aligned}
    \pi^{\mathrm{OSB}}_{\bLambda\given\bZ}(\bLambda\given\nu,\,\bS)
    &=
    C_{\nu,\bPsi,\bZ}
    |\bLambda|^{(\nu-2)/2}\cdot\exp\lcur
        -\frac{1}{2}\cdot\sum_{k=1}^p\frac{q_{kk}^2}{\psi_{kk}^2}-\frac{1}{2}\cdot \sum_{k=1}^{p-1}\mathbf{r}_k^\top\bSigma_{c,k}^{-1}\mathbf{r}_k\rcur,
    \qquad \bLambda\in\calP_p(\calG_{\bZ}),
\end{aligned}
\end{equation}
where
\begin{equation}
\label{eq:osb_precision_constant}
    C_{\nu,\bPsi,\bZ}=\lsq 2^{p\nu/2+z}\cdot\pi^{z/2}\cdot\prod_{k=1}^p\lcur
            \Gamma\lrnd\frac{\nu+z_k}{2}\rrnd\cdot\psi_{kk}^{\nu+z_k}\rcur\cdot
        \prod_{k=1}^{p-1}|\bSigma_{c,k}|^{1/2}\rsq^{-1}.
\end{equation}
Empty covariance determinants are taken to equal one, and quadratic forms over empty vectors are zero. 
The normalizing constant is explicit because it follows from the normalized distributions of the free Cholesky coordinates and their change-of-variables Jacobian.

When $\bS=\psi^2\cdot \IdentityMat$, then $\bmu_{c,k}=\mathbf{0}$ and $\bSigma_{c,k}=\psi^2\cdot\IdentityMat_{z_k}$, define:
\begin{equation*}
        R_{\bZ}(\bQ)=\sum_{k=1}^{p-1}\sum_{j\in\bar{\calZ}_k}q_{jk}^2,
\end{equation*}
as the sum of squared constrained Cholesky entries.
Since $\operatorname{tr}(\bLambda)=\sum_{j\geq k}q_{jk}^2$, Equation \eqref{eq:osb_precision_density} reduces to:
\begin{equation}
\label{eq:osb_scalar_scale_density_2}
\begin{aligned}
    \pi^{\mathrm{OSB}}_{\bLambda\given\bZ}
    (\bLambda\given\nu,\,\psi^2\cdot\IdentityMat_p)
    &=
    \frac{|\bLambda|^{(\nu-2)/2}}{
        2^{p\cdot\nu/2+z}\cdot\pi^{z/2}\cdot\psi^{p\cdot\nu+2\cdot z}\cdot\prod_{k=1}^p\Gamma\left(\frac{\nu+z_k}{2}\right)
    }\cdot\exp\left\{
        -\frac{\operatorname{tr}(\bLambda)-R_{\bZ}\lrnd\bCf(\bLambda)\rrnd}{2\cdot\psi^2}
    \right\},
\end{aligned}
\end{equation}
for $\bLambda\in\calP_p(\calG_{\bZ})$.

\section{Failure of permutation equivariance for the OSB}
\label{app:osb_order_dependence}
For every $\nu>0$, let
\begin{equation*}
    \bZ=
\begin{pmatrix}
1&1&0\\
1&1&1\\
0&1&1
\end{pmatrix},\qquad\bP=
\begin{pmatrix}
0&1&0\\
1&0&0\\
0&0&1
\end{pmatrix}.
\end{equation*} 
If $\bLambda\sim\mathrm{OSB}_3(\nu,\IdentityMat_3,\bZ)$, then $\bP\bLambda\bP^\top$ does not follow $\mathrm{OSB}_3(\nu,\IdentityMat_3,\bP\bZ\bP^\top)$.
Indeed, in the ordering $(1,2,3)$, the missing edge $(1,3)$ implies $q_{31}=0$.
The independent free entries satisfy $q_{32}\sim\Norm(0,1)$ and $q_{33}^2\sim\chi^2_\nu$.
Hence
\begin{equation*}
    \lambda_{33}=q_{32}^2+q_{33}^2\sim\chi^2_{\nu+1}.
\end{equation*}
Since $\bP$ leaves the third coordinate unchanged, $[\bP\bLambda\bP^\top]_{33}$ has the same distribution.
Now let $\bLambda'\sim \mathrm{OSB}_3(\nu,\IdentityMat_3,\bP\bZ\bP^\top)$, and write $\bLambda'=\bQ'\bQ'^\top$. The permuted graph has edges $\{(1,2),(1,3)\}$, so its column counts are $z'_1=2$ and $z'_2=z'_3=0$.
The missing edge $(2,3)$ yields
\begin{equation*}
    q'_{32}=-\frac{q'_{31}\cdot q'_{21}}{q'_{22}}.
\end{equation*}
Therefore,
\begin{equation*}
\lambda'_{33}
 =(q'_{31})^2+\frac{(q'_{31})^2\cdot (q'_{21})^2}{(q'_{22})^2}+(q'_{33})^2.
\end{equation*}
The first and last terms are independent and distributed as $\chi^2_1$ and $\chi^2_{\nu}$, respectively, so that their sum is distributed as $\chi^2_{\nu+1}$, while the second term is strictly positive almost surely.
Hence $\lambda'_{33}$ is strictly stochastically larger than a $\chi^2_{\nu+1}$ random variable, so it does not follow $\chi^2_{\nu+1}$, and the two matrix distributions differ.

\section{Details on the MCMC algorithm}

\subsection{Gaussian proposal for an active edge}
\label{app:propb}

Fix $\bD$, an ordered pair $j>k$, and all augmented coordinates other than $(z^{\bD}_{jk},\tilde b_{jk})$. Throughout the derivation set $z^{\bD}_{jk}=1$, write $b=\tilde b_{jk}$ and let $\by_i^{\bD}=\bD\by_i$. Since $\bLambda=\bD^\top\tilde{\bQ}\tilde{\bQ}^\top\bD$, the Gaussian log-likelihood is, up to an additive constant,
\[
 \sum_{\ell=1}^p\left\{n\log\tilde q_{\ell\ell}
 -\frac12\sum_{i=1}^n\big[(\by_i^{\bD})^\top\tilde{\bQ}_{\cdot\ell}\big]^2\right\}.
\]
Note that all diagonal entries and all columns preceding $k$ are fixed as $b$ varies, while column $k$ and successive ones are affected by $b$. However, we construct the proposal for $b$ under a \textit{birth move}, say $g_1$, only from the $k$th summand and the $\Norm(0,1)$ prior.

Let $\bS=\bPsi\bPsi^{\top}$ and $\bS^\bD=\bD\bPsi\bPsi^\top\bD^\top=\bPsi^{\bD}{\bPsi^{\bD}}^{\top}$. As reported in Equation \eqref{eq:qdistoffdiag}, the ordinary Bartlett column below the diagonal, given $\tilde q_{kk}$, has mean and covariance
\[
 \bm m_k=\frac{\tilde q_{kk}}{\psi^{\bD}_{kk}}\bpsi^{\bD}_{k},\qquad
 \bV_k=\bPsi^{\bD}_{kk}{\bPsi^{\bD}_{kk}}^\top.
\]
The constrained entries of column $k$, say $\bq_{\bar{\calZ}_k,k}=\bq_k^*$, are fixed by Equation~\eqref{eq:sparsecondchol} using earlier columns and $\tilde q_{kk}$. Conditioning on these entries in Equation~\eqref{eq:sbqdistoffdiag}, the free elements in $\calZ_k$ have conditional mean $\bmu_c$ and covariance $\bSigma_c$, computed from $\bm m_k$ and $\bV_k$. For brevity, we write
\[
 \bmu_{\calZ_k,k}:=\bmu_c\lrnd \tilde q_{kk},\,\bPsi^{\bD}_k,\,\bq_k^*\rrnd,\qquad
 \bSigma_{\calZ_k,k}:=\bSigma_c\lrnd\bPsi^{\bD}_k\rrnd.
\]


Write $\tilde{\bQ}_{\calZ_k,k}=\bmu_{\calZ_k,k}+\bSigma_{\calZ_k,k}^{1/2}\tilde{\bB}_{\calZ_k,k}$, where $\bSigma_{\calZ_k,k}^{1/2}$ is the same square-root factor used in the map of Equation~\eqref{eq:trasf2}, with rows and columns indexed by $\calZ_k$. Isolating the term containing $b=\tilde b_{jk}$ in free row $r$ gives
\[
 \tilde q_{rk}=
 \underbrace{[\bmu_{\calZ_k,k}]_r+
 \sum_{\substack{\ell\in\calZ_k\\ \ell\ne j}}
 [\bSigma_{\calZ_k,k}^{1/2}]_{r\ell}\,\tilde b_{\ell k}}_{\text{fixed}}
 +[\bSigma_{\calZ_k,k}^{1/2}]_{rj}\,b .
\]
For a non-diagonal $\bS$, a change in $b$ can affect several free rows  $r\geq j$. For observation $i$, weight each row by $y_{ir}^{\bD}=(\by_i^{\bD})_r$ and sum to obtain
\[
 (\by_i^{\bD})^\top\tilde{\bQ}_{\cdot k}=a_i+u_i b,
 \qquad
 u_i=\sum_{r\in\calZ_k} y_{ir}^{\bD}[\bSigma_{\calZ_k,k}^{1/2}]_{rj}.
\]
The constant $a_i$ collects the diagonal entry, the constrained entries and the terms under the brace, each with its corresponding weight $y_{ir}^{\bD}$. Equivalently, it is the value of this scalar product at $b=0$ with the edge kept active.
Multiplying the likelihood contribution of column $k$ by the standard normal prior on $b$ gives
\[
 g_1(b)\ \propto\
 \exp\!\left[-\frac12\left\{b^2+\sum_{i=1}^n(a_i+u_i b)^2\right\}\right].
\]
Inside the braces the coefficient of $b^2$ is $1+\sum_i u_i^2$, and the coefficient of $b$ is $2\sum_i a_i u_i$. In the Gaussian quadratic $\tau_{jk}(b-\eta_{jk})^2$ these coefficients are $\tau_{jk}$ and $-2\tau_{jk}\eta_{jk}$, respectively. Matching them gives
\begin{equation}
\label{eq:g1}
 g_1(b)=\Norm\!\left(b\given \eta_{jk},\tau_{jk}^{-1}\right),\qquad
 \tau_{jk}=1+\sum_{i=1}^n u_i^2,\qquad
 \eta_{jk}=-\frac{\sum_{i=1}^n a_i u_i}{\tau_{jk}}.
\end{equation}

\subsection{Jacobian and MH acceptance probability for $(\tilde{\bB}^{\dagger},\bD^{\dagger})\given\bY$}
\label{app:jacobianB}

For the sake of brevity, let $\tilde{\bB}_{a}=\tilde{\bB}_{\bZ}$ denote the set of active elements of matrix $\tilde{\bB}$ given by the sparsity pattern induced by a given sparsity $\bZ$, with the dependence on the sparsity matrix $\bZ$ kept implicit. 
Let now:
\begin{equation}
    T_{\bZ,\bD}\lrnd\tilde{\bB}_a\rrnd=
    \bD^{\top}
    \tilde{\bQf}^*_{\bZ^{\bD}}\lrnd\tilde{\bB}_a\rrnd
    \tilde{\bQf}^*_{\bZ^{\bD}}\lrnd\tilde{\bB}_a\rrnd^{\top}
    \bD
\end{equation}
be the transformation from the augmented variables to the precision matrix under the sparsity induced by $\bZ$ and ordering $\bD$, where $\bZ^{\bD}$ is the sparsity matrix according to the permutation induced by $\bD$. The deterministic proposal is defined by imposing the following equivalence:
\begin{equation}
    T_{\bZ,\bD^{\dagger}}\lrnd\tilde{\bB}_a^{\dagger}\rrnd
    =
    T_{\bZ,\bD}\lrnd\tilde{\bB}_a\rrnd.
\end{equation}
Hence, by the change-of-variables formula:
\begin{equation}
    \left|
    \frac{\partial \tilde{\bB}_a^{\dagger}}{\partial \tilde{\bB}_a}
    \right|
    =
    \left|
    \frac{\partial T_{\bZ,\bD}\lrnd\tilde{\bB}_a\rrnd}{\partial \tilde{\bB}_a}
    \right|\cdot
    \left|
    \frac{\partial T_{\bZ,\bD^{\dagger}}\lrnd\tilde{\bB}_a^{\dagger}\rrnd}{\partial \tilde{\bB}_a^{\dagger}}
    \right|^{-1}.
\end{equation}
By the chain rule, we can write:
\begin{equation*}
    \frac{\partial T_{\bZ,\bD}\lrnd\tilde{\bB}_a\rrnd}{\partial \tilde{\bB}_a}=\frac{\partial \bD^{\top}
    \tilde{\bQ}\,\tilde{
    \bQ}^{\top}
    \bD}{\partial \tilde{\bQ}}\lrnd\tilde{\bB}_a\rrnd\cdot \frac{\partial\bQf^*_{\bZ^{\bD}}\lrnd\tilde{\bB}_a\rrnd
    }{\partial \tilde{\bB}_a}=\bD^{\top}\frac{\partial 
    \tilde{\bQ}\,\tilde{
    \bQ}^{\top}
    }{\partial \tilde{\bQ}}\lrnd\tilde{\bB}_a\rrnd\bD\, \frac{\partial\bQf^*_{\bZ^{\bD}}\lrnd\tilde{\bB}_a\rrnd
    }{\partial \tilde{\bB}_a},
\end{equation*}
where $\tilde{\bQ}=\tilde{\bQf}^*_{\bZ^{\bD}}\lrnd\tilde{\bB}_a\rrnd$.
The permutation matrix $\bD$ has determinant equal to $\pm 1$ by definition and does not affect the absolute value of the Jacobian, hence:
\begin{equation}
\label{eq:jacDeco}
    \left|
    \frac{\partial T_{\bZ,\bD}\lrnd\tilde{\bB}_a\rrnd}{\partial \tilde{\bB}_a}
    \right|=\left|
    \frac{\partial 
    \tilde{\bQ}\,\tilde{
    \bQ}^{\top}
    }{\partial \tilde{\bQ}}\lrnd\tilde{\bB}_a\rrnd\right|\cdot \left| \frac{\partial\tilde{\bQf}^*_{\bZ^{\bD}}\lrnd\tilde{\bB}_a\rrnd
    }{\partial \tilde{\bB}_a}
    \right|
\end{equation}
The evaluation of the first term is given in Appendix \ref{app:OSBDens}, returning the following expression for the first term of Equation \eqref{eq:jacDeco}:
\begin{equation*}
    \left| \frac{\partial\tilde{\bQ}\,\tilde{\bQ}^{\top}}{\partial \tilde{\bQ}}\right|=\prod_{k=1}^p\left| \frac{\partial\lsq\tilde{\bQ}\,\tilde{\bQ}^{\top}\rsq_{\cdot k}}{\partial \tilde{\bq}_{k}}\right|=2^p\cdot \prod_{k=1}^p\tilde{q}_{kk}^{z^{\bD}_k+1}=2^p\cdot \prod_{k=1}^p\lrnd\psi^{\bD}_{kk}\cdot \tilde{b}_{kk}\rrnd^{z^{\bD}_k+1},
\end{equation*}
where the last equality arises from substituting each element of $\tilde{\bQ}$ by its expression in terms of $\tilde{\bB}_a$ and $\bPsi^{\bD}$.

We can then move to the evaluation of the second term of Equation \eqref{eq:jacDeco}. The definition of $\tilde{\bQf}^*_{\bZ^{\bD}}\lrnd\tilde{\bB}_a\rrnd$ is given in Equation \eqref{eq:trasf} and corresponds to the following column-wise expression:
\begin{equation}
\label{eq:trasf2}
\begin{aligned}
    \tilde{q}_{jk}=q^*_{\bZ^{\bD}}\lrnd\tilde{\bB}\rrnd_{jk}:=\begin{cases}
        \psi^{\bD}_{kk}\cdot \tilde{b}_{kk}, \quad &j=k\\
        q^*_{jk}\lrnd\tilde{\bQ}_{1:k-1},\, \tilde{q}_{kk}\rrnd,
    \quad &j\in\bar{\calZ}^{\bD}_{k}\\
    \bmu_c\lrnd \tilde{q}_{kk},\,\bPsi^{\bD}_{k},\,\tilde{\bq}_{k,\bar{\calZ}^{\bD}_{k}}\rrnd+\bSigma_c\lrnd\bPsi^{\bD}_{k}\rrnd^{\frac{1}{2}}\tilde{\bb}_{k, \calZ^{\bD}_{k}},
    \quad &j\in\calZ^{\bD}_{k},
    \end{cases}
\end{aligned}
\end{equation}
for $k=1,\dots,p$. Deriving column by column, we have:
\begin{equation*}
    \frac{\partial\lsq\bQf^*_{\bZ^{\bD}}\lrnd\tilde{\bB}_a\rrnd\rsq_{jk}}{\partial \tilde{b}_{\ell k}}=\begin{cases}
        \psi^{\bD}_{kk} \qquad &\ell=j=k\\
        \frac{\partial q^*_{jk}\lrnd\tilde{\bQ}_{1:k-1},\, \psi^{\bD}_{kk}\cdot \tilde{b}_{kk}\rrnd}{\partial\tilde{b}_{kk}}\qquad &\ell=k, \,j\in\bar{\calZ}^{\bD}_k\\
        \frac{\partial \bmu_c\lrnd\psi^{\bD}_{kk}\cdot \tilde{b}_{kk},\, \bPsi^{\bD}_{k},\,\tilde{\bq}_{k, \bar{\calZ}^{\bD}_k}\rrnd}{\partial\tilde{b}_{kk}}\qquad \qquad &\ell=k,\,j\in\calZ^{\bD}_k\\
        \lsq\bSigma_c\lrnd\bPsi^{\bD}_k\rrnd^{1/2}\rsq_{j\ell} \qquad &\ell\in\calZ^{\bD}_k,\,j\in\calZ^{\bD}_k\\
        0 \qquad &\text{otherwise}.
    \end{cases}
\end{equation*}
Therefore, the resulting matrix is block-lower-triangular with two blocks: a $1\times 1$ block with $\psi^{\bD}_{kk}$ and a second $z^{\bD}_k\times z^{\bD}_k$ block with $\bSigma_c\lrnd\bPsi^{\bD}_k\rrnd^{1/2}$. The determinant of the $k$-th column is:
\begin{equation*}
    \left|\frac{\partial\lsq\tilde{\bQf}^*_{\bZ^{\bD}}\lrnd\tilde{\bB}_a\rrnd\rsq_{\cdot k}}{\partial \tilde{\bb}_{a,k}}\right|=\psi^{\bD}_{kk}\cdot\left|\bSigma_c\lrnd\bPsi^{\bD}_k\rrnd\right|^{1/2}.
\end{equation*}
Arranging the Jacobian of subsequent columns one after the other, we end up once again with a block-lower-triangular matrix and the corresponding determinant is:
\begin{equation*}
    \left|\frac{\partial\tilde{\bQf}^*_{\bZ^{\bD}}\lrnd\tilde{\bB}_a\rrnd}{\partial \tilde{\bB}_a}\right|=\prod_{k=1}^p\psi^{\bD}_{kk}\cdot\left|\bSigma_c\lrnd\bPsi^{\bD}_k\rrnd\right|^{1/2}.
\end{equation*}
Combining the two pieces, we finally get:
\begin{equation*}
\begin{aligned}
        \left|
    \frac{\partial T_{\bZ,\bD}\lrnd\tilde{\bB}_a\rrnd}{\partial \tilde{\bB}_a}
    \right|&=2^p\cdot \prod_{k=1}^p\lrnd\psi^{\bD}_{kk}\cdot \tilde{b}_{kk}\rrnd^{z^{\bD}_k+1}\cdot \prod_{k=1}^p\psi^{\bD}_{kk}\cdot\left|\bSigma_c\lrnd\bPsi^{\bD}_k\rrnd\right|^{1/2}=\\
    &=2^p\cdot \prod_{k=1}^p\lrnd\psi^{\bD}_{kk}\rrnd^{z^{\bD}_k+2}\cdot\left|\bSigma_c\lrnd\bPsi^{\bD}_k\rrnd\right|^{1/2}\cdot \tilde{b}_{kk}^{z^{\bD}_k+1}.
\end{aligned}
\end{equation*}
When taking the ratio of the determinants for $\bD$ and $\bD^{\dagger}$, the surviving terms are:
\begin{equation}
     \left|
    \frac{\partial \tilde{\bB}_a^{\dagger}}{\partial \tilde{\bB}_a}\right|=
    \frac{\prod_{k=1}^p\lrnd\psi^{\bD}_{kk}\rrnd^{z^{\bD}_k+2}\cdot\left|\bSigma_c\lrnd\bPsi^{\bD}_k\rrnd\right|^{1/2}\cdot \tilde{b}_{kk}^{z^{\bD}_k+1}}{\prod_{k=1}^p\lrnd\psi^{\bD^{\dagger}}_{kk}\rrnd^{z^{\bD^{\dagger}}_k+2}\cdot\left|\bSigma_c\lrnd\Psi^{\bD^{\dagger}}_k\rrnd\right|^{1/2}\cdot \lrnd{\tilde{b}^{\dagger}_{kk}}\rrnd^{z^{\bD^{\dagger}}_k+1}},
\end{equation}
yielding the following Metropolis acceptance probability:
\begin{equation}
    \alpha^{\tilde{\bB},\bD}=\min\lcur 1,\,\frac{\pi_{\bB_a\given\bZ^{\bD^{\dagger}}}\lrnd\tilde{\bB}_a^{\dagger}\rrnd
    }{
    \pi_{\bB_a\given\bZ^{\bD}}\lrnd\tilde{\bB}_a\rrnd
    }\cdot\frac{\prod_{k=1}^p\lrnd\psi^{\bD}_{kk}\rrnd^{z^{\bD}_k+2}\cdot\left|\bSigma_c\lrnd\bPsi^{\bD}_k\rrnd\right|^{1/2}\cdot \tilde{b}_{kk}^{z^{\bD}_k+1}}{\prod_{k=1}^p\lrnd\psi^{\bD^{\dagger}}_{kk}\rrnd^{z^{\bD^{\dagger}}_k+2}\cdot\left|\bSigma_c\lrnd\Psi^{\bD^{\dagger}}_k\rrnd\right|^{1/2}\cdot \lrnd{\tilde{b}^{\dagger}_{kk}}\rrnd^{z^{\bD^{\dagger}}_k+1}}\rcur.
\end{equation}
Whenever $\bS=\psi^2\cdot\IdentityMat_p$ then $\bPsi=\psi\cdot \IdentityMat_p$ and, consequently, $\psi_{kk}^{\bD}=\psi$ and $\prod_{k=1}^p|\bSigma_c\lrnd\bPsi^{\bD}_k\rrnd|=\psi^{2\cdot z^{\bD}}$ across all columns $k=1,\dots,p$ and for any order $\bD\in\calD_p$. Therefore, in such a particular case, the Jacobian ratio reduces to:
\begin{equation*}
    \left|
    \frac{\partial \tilde{\bB}^{\dagger}}{\partial \tilde{\bB}}\right|=\frac{\prod_{k=1}^p \tilde{b}_{kk}^{z^{\bD}_k+1}}{\prod_{k=1}^p \lrnd{\tilde{b}^{\dagger}_{kk}}\rrnd^{z^{\bD^{\dagger}}_k+1}}
\end{equation*}

\newpage
\section{Further results for gene expression data}\label{sec_app:results}
\begin{figure}[H]
    \centering
    \begin{subfigure}[b]{.4\textwidth}
        \centering
        \includegraphics[width=0.95\linewidth]{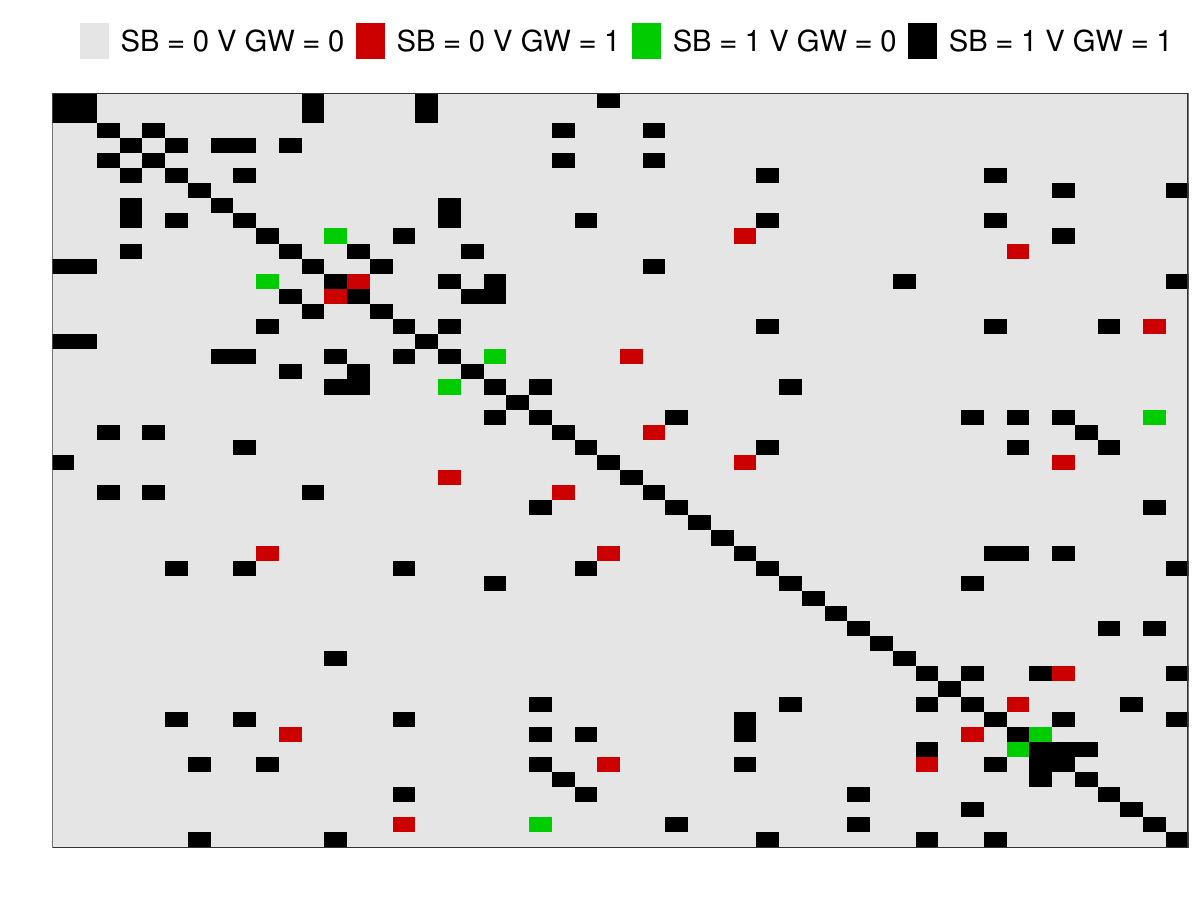}
        \caption{}
        \label{fig:compgene50}
    \end{subfigure}
    \begin{subfigure}[b]{.4\textwidth}
        \centering
       \includegraphics[width=0.95\linewidth]{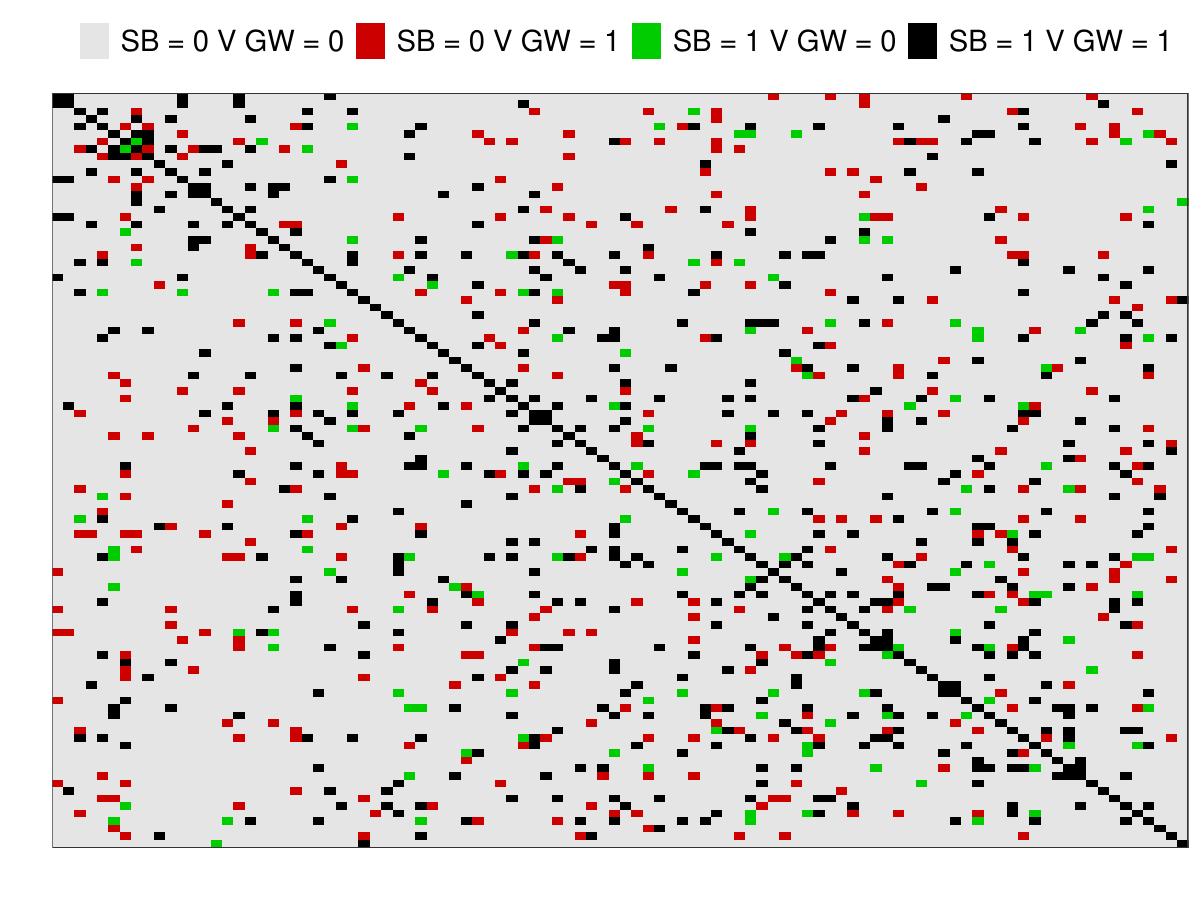}
        \caption{}
        \label{fig:compgene100}
    \end{subfigure}
    \caption{Comparison of the estimated $\hat{\bZ}$ by the $\calG$-Wishart and the S-Bartlett prior for (a) $p=50$ and (b) $p=100$.}
\end{figure}

Figure \ref{fig:compgene50} and Figure \ref{fig:compgene100} show the differences between the estimated $\hat{\bZ}$ when using the $\calG$-Wishart and the S-Bartlett prior for $p=50$ and $p=100$, respectively. On the one hand, the grey and black colors highlight agreement between the two methods, i.e. equivalent estimates of $\hat{z}_{jk} = 0$ and $\hat{z}_{jk} = 1$. On the other hand, there is disagreement between the two methods: the green color highlights cells that are turned on by the S-Bartlett but turned off by the $\calG$-Wishart, while the red color is for the opposite case. The percentage of mismatch is equal to 1.1\% of cells for $p=50$ and to 5\% for $p=100$.

\end{document}